\documentclass[fleqn,usenatbib]{mnras}

\usepackage{newtxtext,newtxmath}

\usepackage[T1]{fontenc}

\DeclareRobustCommand{\VAN}[3]{#2}
\let\VANthebibliography\thebibliography
\def\thebibliography{\DeclareRobustCommand{\VAN}[3]{##3}\VANthebibliography}

\usepackage{graphicx}	
\usepackage{amsmath}	
\usepackage{lipsum}
\usepackage{subcaption}         
\usepackage{xcolor}             
\usepackage{lscape}             
\usepackage{placeins}           
\usepackage{booktabs}
\usepackage{comment}

\usepackage{array}
\usepackage{ulem}
\usepackage{soul}

\newcommand{\msun}{{\rm M}_\odot}

\newcolumntype{F}{>{\centering\arraybackslash}m{1.3cm}}
\newcolumntype{V}{>{\centering\arraybackslash}m{1.7cm}}
\newcolumntype{W}{>{\centering\arraybackslash}m{3.2cm}}
\newcommand{\T}{\rule[-1.6ex]{0pt}{4.4ex}}

\title[Pop III IMF from EMP stars]{Signatures of the first stars among local extremely metal-poor descendants \\ I. Population III IMF inference and detection prospects with JWST}

\author[F. Gabrielli et al.]{
Francesco Gabrielli,$^{1,2}$\thanks{E-mail: francesco.gabrielli@physics.uu.se}
Thomas Nordlander,$^{1}$
Kiril Maltsev,$^{3}$
Georgios Manioudakis,$^{1}$
and Erik Zackrisson$^{1}$
\\
$^{1}$Department of Physics and Astronomy, Uppsala University, Box 524, SE-751 20 Uppsala, Sweden\\
$^{2}$National Institute for Nuclear Physics - INFN, Sezione di Trieste, I-34127 Trieste, Italy\\
$^{3}$Max-Planck-Institute for Astronomy, Königstuhl 17, 69117 Heidelberg, Germany
}

\date{Accepted XXX. Received YYY; in original form ZZZ}

\pubyear{\the\year{}}

\begin{document}
\label{firstpage}
\pagerange{\pageref{firstpage}--\pageref{lastpage}}
\maketitle

\begin{abstract}
Extremely metal-poor (EMP) stars in the local Universe carry the chemical imprint of the first supernovae (SNe), thus providing precious information on the initial mass function (IMF) of Population III (Pop III) stars. However, several limitations can strongly affect the reliability of the inference, including theoretical yields degeneracy and EMP sample sparseness. In this work, we aim to provide a testable methodology for Pop III IMF fitting.
We considered up-to-date EMP abundances from the SAGA database, corrected for 3D and non-LTE effects. We then estimated the slope of the Pop III IMF, $\alpha$, via a forward-modeling approach with an assumed true slope, $\alpha_{\rm true}$, and under different modeling assumptions. This allowed us to quantify the effects of modeling biases onto the $\alpha$-parameter inference, and to identify a preferred methodology for inferring the Pop III IMF.
We found a bias, $\Delta\alpha=\langle\alpha\rangle-\alpha_{\rm true}$, that affects every analysis in the literature, to different degrees. Constraints on SN ejecta dilution and remnant mass can alleviate the model degeneracy and thus reduce the bias. After correcting our EMP sample results for the predicted bias, we inferred a Pop III IMF slope of $2.26^{+0.31}_{-0.30}$ -- consistent with the canonical Salpeter-like IMF. Finally, we showcased how our results can be employed to study the detectability of Pop III signatures at high redshift with \texttt{JWST}.
\end{abstract}




\section{Introduction}

Population III (Pop III) stars were the first stars to ever appear in the Universe, in a pristine gas mainly composed of hydrogen (H), helium (He), and traces of lithium (Li) \citep{Abel_2002,Bromm_2002,Bromm_2013,Klessen23}. They are believed to have started forming around ${\sim}\,100{-}200$ Myr after the Big Bang, corresponding to $z{\sim}\,30{-}20$ \citep{Klessen23,Hartwig_2022}, living short lives before disappearing in supernova (SN) explosions \citep{Schaerer_2002,Heger_2003}. Pop III SNe were the drivers of the second phase of enrichment of the Universe after the Big Bang \citep{Schneider_2002,Ricotti_2004}, releasing heavier elements up to the iron (Fe) group into the interstellar medium (ISM) \citep{Heger_2002,Umeda_2002,Heger_2010,Nomoto_2013}. Due to their extreme distance from us, Pop III stars are yet to be discovered \citep{Klessen23,Trussler23,Zackrisson24}, and little is known about their properties. Two quantities that are particularly obscure are the Pop III star formation rate density (SFRD) and initial-mass function (IMF) \citep{Jaacks_2019,Hartwig_2022,Klessen23,Gessey-Jones25}. It is traditionally believed that Pop III stars were statistically more massive than Population II/I (Pop II/I) stars that we observe in our local Universe \citep{Abel_2002,Bromm_2002,Hirano_2014,Hirano_2015}, an expectation that could be probed by recent observations with the James Webb Space Telescope (\texttt{JWST}) \citep{Vanzella_2023,Maiolino_2024,Fujimoto_2025}. On the other hand, indications exist about a possible similarity between the IMF of Pop III and Pop II/I stars \citep{Clark_2011,Greif_2011,Fraser_2017,Welsh_2021,Lapi_2024,Gabrielli_2024b}, hinting at a universal IMF \citep[e.g.,][]{Kroupa_2002,Chabrier_2003,Hennebelle_2024}. Constraining the Pop III IMF is of paramount importance due to its key role for a myriad of astrophysical topics, from feedback and enrichment in the Early Universe \citep[e.g.,][]{Wise2012,Klessen2023}, to the production of intermediate-mass black holes (BHs) and/or supermassive-BH seeds \citep[e.g.,][]{Madau2001,Volonteri2010,Inayoshi2020,Mestichelli_2024,Mestichelli_2026b} and pair-instability SNe \citep[PISNe; e.g.,][]{Heger_2002,Whalen_2013,Gabrielli_2024a}.

An alternative route exists to study the Pop III IMF beside direct observation, relying on second-generation stars that formed directly in the Pop III enriched medium \citep{Tumlinson_2006,Frebel_2015}. Throughout the expansion and evolution of the Universe, these stars witnessed the birth and death of all the subsequent stellar generations, that exhibited higher and higher metallicities and in turn contributed to the ISM enrichment. It is believed that the least-massive among these second-generation stars still survive to this day, as ancient, extremely metal-poor (EMP) stars observed in the Milky Way and local galaxies \citep{Beers_2005,Hartwig_2015,Magg_2019,Frebel_2015}. The chemical composition of EMP stars thus carries precious information on feedback from Pop III stars \citep[e.g.,][]{Umeda_2005,Keller_2014,Aoki_2014,Nomoto_2013}, providing a promising way to shed light on their properties.

Over the last decade, some works have been attempting to constrain the Pop III IMF from EMP abundances (\citealp{Fraser_2017,Ishigaki_2018,Jiang_2024,Jiang_2025}; see also \citealp{Salvadori_2019} and \citealp{Koutsouridou_2024} for constraints on very-massive first stars). However, a rigorous test of the methodology adopted therein is still lacking. This is essential due to the existence of key limitations that can potentially hamper its validity. First, the theoretical yields provided by stellar evolution and explosion models suffer from severe uncertainties \citep[e.g.,][]{Heger_2010,Nomoto_2013,Takahashi_2018_b,Grimmett_2018}. In particular, stellar models with different properties can produce very similar yield patterns if explosion parameters are tuned. This gives rise to a strong degeneracy that can drastically limit their ability to constrain the progenitor properties. This adds to the discreteness of the model grids in terms of covered parameter space, that should not be overlooked. Second, the size of the available EMP sample is still limited \citep[e.g.,][]{Suda_2008,Abohalima_2018,Koutsouridou_2025}, which can also affect the reliability of the results.

In this work, we present a testable methodology to constrain the Pop III IMF based on the chemical composition of local EMP stars. We considered an up-to-date catalogue of EMP stars in the Milky Way \citep{Koutsouridou_2025}, and matched their abundance patterns to theoretical yields from stellar evolution models, thus inferring the properties of the exploding Pop III progenitors. Following a forward-modeling approach, we then assumed a ``true'' Pop III IMF, and self-consistently generated a mock sample of synthetic EMP abundances, to which we applied our methodology. This allowed us to investigate possible causes of systematic under- and over-prediction of the Pop III IMF slope, including model degeneracy and discreteness, and sample sparseness. We then exploited the results of our synthetic test to obtain bias-corrected constraints on the Pop III IMF. In an effort to refine the methodology, we also accounted for minimum dilution in the ISM \citep{Magg_2020}, and remnant-mass conditions for explosion and enrichment \citep{Zhang_2008,Jiang_2024,Jiang_2025}. We finally showcased the application of our Pop III IMF results to study the detectability of Pop III signatures at high redshift with \texttt{JWST}.

The paper is structured as follows. In Sect.~\ref{sec:methods}, we describe the methods employed in this work, including our synthetic test of the methodology. In Sect.~\ref{sec:results}, we present the test outcomes and our final bias-corrected Pop III IMF estimate, including the effect of minimum dilution in ISM. In Sect.~\ref{sec:discussion}, we discuss our results and explore the impact of adopting a remnant-mass criterion. Moreover, we compare our findings with previous works, discuss some caveats, and present an application to high-redshift Pop III observables. We finally draw our conclusions in Sect.~\ref{sec:conclusions}.

\section{Methods}\label{sec:methods}

We employed the \texttt{STARFIT} code\footnote{\url{https://github.com/conradtchan/starfit} and \url{https://starfit.readthedocs.io/en/latest/}} to match EMP stellar abundances to theoretical yields from stellar evolution models. We considered the models by \cite{Heger_2010}, with an update from 2012\footnote{\url{https://starfit.org/data/db/databases}}, that we will refer to as HW12. This indeed represents, to our knowledge, the most complete set of models for zero-metallicity core-collapse SN (CCSN) progenitors in terms of parameter coverage. In this way, we were able to infer the properties of the exploding Pop III progenitors, namely the zero-age main sequence (ZAMS) mass, $M_{\rm ZAMS}\equiv M$, the explosion energy, $E_{51}=E/10^{51}$ erg, and the mixing fraction, $X$, defined as the fraction of the He core that is dredged up and mixed with the outer layers. In addition, \texttt{STARFIT} considers a dilution factor, defined as $f_{\rm dil}=\log_{\rm 10}(M_{\rm ej}/M_{\rm dil})$, where $M_{\rm ej}$ is the mass ejected in the SN, and $M_{\rm dil}$ is the ISM mass by which it gets diluted. $f_{\rm dil}$ is treated as an offset in the chi-square computation (see below), effectively allowing to account for dilution in the ISM when fitting abundances \citep{Heger_2010}. 

Zero-metallicity stars with ZAMS masses above $100\, \msun$ are expected to explode as (pulsational)PISNe \citep[e.g.,][]{Heger_2002,Heger_2003,Woosley_2017}. \cite{Heger_2002} provided models for zero-metallicity PISN progenitors. However, we did not find any compatibility of model-predicted yields with the observed \cite{Koutsouridou_2025} sample. Therefore we decided to discard these models. This lack of PISN-descendants identifications is a common result in the literature, and it is linked to the assumption of mono-enrichment that we make in this work. Namely, we assume that each EMP star was enriched by only one Pop III SN, as usually done in studies comparing the abundances of EMP stars with SN yields \citep[e.g.,][]{Umeda_2005,Tominaga_2007,Joggerst_2010,Tominaga_2014,Fraser_2017,Ishigaki_2018,Hansen_2020,Jiang_2024,Jiang_2025}. However, simulations suggest that Pop III stars form in small groups \citep{Clark_2011,Greif_2011}, so that more than one Pop III SN may contribute to the same EMP star \citep{Cooke_Madau_2014,Hartwig_2019}, while later Pop II SNe can dilute or erase the Pop III chemical signature \citep{Ji_2015,Vanni_2023}. Estimates of the mono-enriched fraction vary widely, from about $1\%$ of second-generation stars, to $\sim 32\%$ of the observed EMP stars, with mono-enrichment more likely at lower metallicity \citep{Hartwig_2018b,Hartwig_2023,Hirai_2025}. Even for a single SN, the observed abundances depend on how the ejecta mix with the surrounding gas \citep{Ritter_2015,Sluder_2016,Magg_2020,Aggarwal_2026a,Aggarwal_2026b}. Allowing for multiple enriching SNe changes the inferred Pop III properties \citep[e.g.,][]{Welsh_2021,Jiang_2024}, so the mono-enrichment assumption can affect the IMF constraints derived here. See Sect.~\ref{sec:discussion} for a discussion of future developments of our methodology, including the implementation of multi-enrichment, and the consequences for the identification of PISN descendants.

In the next sections, we describe in detail the different steps of our methodology, and the forward-modeling approach that we adopt to test it.

\subsection{EMP stars selection}\label{sec:methods_EMPselection}

We considered the most extensive and up-to-date catalogue of EMP stellar abundances in the MW from the SAGA database, provided by \cite{Koutsouridou_2025} with corrections for 3D and non-LTE effects. Evolutionary carbon abundance corrections from \cite{Placco_2014} were also included where available. In order to confidently select second-generation Pop III descendants, and avoid contaminating our EMP sample with stars that were also enriched by Pop II stars, we applied a metallicity cut of $[\rm Fe/H]\leq-3.5$, following \cite{Koutsouridou_2025}. Moreover, as our baseline we considered all EMP stars that have a direct measurement for both Fe and Mg, thus effectively excluding those cases where poor element coverage does not allow us to constrain the progenitor properties. The \cite{Koutsouridou_2025} database provides abundances from different sources, even for the same EMP stars. In such cases, we selected firstly the reference with highest element coverage, and secondly the most recent one. We finally ended up with a sample of 131 EMP stars, compared, e.g., to the 53 EMP stars used by \cite{Fraser_2017}, or the 40 EMP sample of \cite{Jiang_2025} (see Sect.~\ref{sec:comparison} for more details).

Following \cite{Fraser_2017}, when fitting abundances with \texttt{STARFIT}, we discarded Li abundances, due to their high variability during a star's life. Moreover, we combined C, N, and O abundances, that are indeed connected by the CNO cycle, and treated Sc and Cu abundances as lower limits, due to their different nucleosynthetic pathways \citep{Heger_2010}. Finally, we only considered elements with atomic number up to $Z=30$, since the origin of heavier elements past the iron group in Pop III stars is uncertain.

\subsection{Progenitor mass, explosion energy, and mixing fraction correlations}\label{sec:methods_grid}

In order to assign realistic explosion energies and mixing fractions to our mock EMP stars, we first ran \texttt{STARFIT} over our selected catalogue of EMP stellar abundances from \cite{Koutsouridou_2025}. Following \cite{Fraser_2017}, we converted all abundances to [X/H] format, and randomly perturbed them for 1000 times, in order to account for abundance measurement uncertainties. In the case of direct measurements, we adopted a Gaussian distribution $\mathcal{N}([\rm X/H]_{obs},\sigma_{\rm obs})$, where $\rm [X/H]_{\rm obs}$ is the reported abundance, and $\sigma_{\rm obs}$ is its uncertainty. For upper limits we instead used a uniform distribution $\mathcal{U}(-8,[\rm X/H]_{obs})$. In the absence of $\sigma_{\rm obs}$, we considered a conservative value of 0.2 dex. We then converted the perturbed abundances to $\log_{\epsilon}(\rm X)$ format\footnote{$\log_{\epsilon}(\rm X) = \log_{10}(N_{\rm X}/N_{\rm H}) + 12$, where $N_{\rm X}$ and $N_{\rm H}$ are the number densities of element X and hydrogen, respectively.}, and applied \texttt{STARFIT}. In order to consider only the best \texttt{STARFIT} solutions, we imposed that the reduced chi square be $\chi^2_{\nu}=\chi^2/\nu < 3$, where $\nu$ is the number of degrees of freedom\footnote{$\nu=N_{\rm data}-N_{\rm par}$. In \texttt{STARFIT}, $N_{\rm data}$ is the number of element abundances available for a given star, while $N_{\rm par}=1$ is the number of free parameters. These only include the dilution factor, $f_{\rm dil}$, since $M_{\rm ZAMS}$, $E_{\rm 51}$ and $X$ are instead selected from a discrete grid of values.}. For each EMP star, we thus got distributions of $\leq1000$ best-fit values for the $\rm ZAMS$ masses, explosion energies, and mixing fractions of the Pop III progenitors, corresponding to the 1000 perturbations. Some EMP stars might indeed not retain any solution and thus be excluded from the analysis. Finally, we gathered all these solutions in a three-dimensional grid, that self-consistently provides the physical correlations between the inferred properties of the Pop III progenitors. See Appendix~\ref{sec:appendix_MEX_grids} for a description of such correlations. In the next section, we explain how we made use of this information in our synthetic test.

\subsection{Synthetic test}\label{sec:methods_synthetic_test}

We started by assuming a ``true'' IMF in the form of a power law, $\phi(M)\propto M^{-\alpha}$, with fixed slope $\alpha\equiv\alpha_{\rm true}$, defined in the interval $[9.6,100]\,\msun$. This is indeed the range of masses in which stars are able to form a Fe core and explode as CCSNe in the HW12 models. We did not consider masses above $100\,\msun$, since over this high-mass range we expect Pop III stars to collapse to BHs without a neutrino-driven SN explosion -- except if they end up as (pulsational)PISNe. Though, as explained above, we did not find any confident PISN descendant in the \cite{Koutsouridou_2025} sample. We then generated a mock sample of 100 stars with masses randomly drawn from the true IMF, approximating each mass to the closest value in the HW12 grid. We assigned an explosion energy and mixing fraction to each mock star based on the grid of Pop III progenitor properties presented in the previous section, and mock abundance patterns from the HW12 models for the corresponding $M_{\rm ZAMS}$-$E_{51}$-$X$ combination. In particular, we only considered theoretical yields for the elements present in the EMP star list, either as direct measurements or upper limits. First we treated all of them as direct measurements, and we then converted to upper limits only those yields lying below the observational limits from \cite{Keller_2014,Nordlander_2019}\footnote{Additionally, we imposed $\rm [C/H]<-4.5$, $\rm [Mg/H]<-6.0$, and $\rm [Ca/H]<-9.0$, since these species have direct measurements in \cite{Keller_2014,Nordlander_2019}.}. See Appendix \ref{sec:appendix_mock_abundances} for more details on the mock abundances.

Once our mock catalogue of EMP stars was completed, we ran \texttt{STARFIT} over it, similarly as described in Sect.~\ref{sec:methods_grid} for constructing the $M_{\rm ZAMS}$-$E_{51}$-$X$ grid. In particular, we perturbed the mock abundances for 100 times, and only kept \texttt{STARFIT} solutions with $\chi^2_{\nu}<3$. For each mock EMP star, we thus obtained a distribution of $\leq 100$ perturbed Pop III progenitor ZAMS masses. See Fig.~\ref{fig:mass_histograms} for example $M_{\rm ZAMS}$ histograms. Following \cite{Fraser_2017}, we then randomly extracted one $M_{\rm ZAMS}$ value from each histogram, thus building a distribution of Pop III ZAMS masses.

By fitting such distribution with the power-law IMF defined above, we inferred a best estimate for the Pop III IMF slope $\alpha$. Differently from \cite{Fraser_2017}, we employed an unbinned maximum-likelihood-estimation (MLE) method, that has the advantage of being immune to artificial binning biases. We defined the likelihood $\mathcal{L}(\alpha)$ by simply employing the IMF as a probability density function, $p(\log M)$, reformulated as a function of the mass logarithm to ease convergence:
\begin{equation}\label{eq:likelihood}
\begin{aligned}
p(\log M)&=\ln 10\cdot a\cdot10^{a\cdot\log M}/(M_{\rm max}^a-M_{\rm min}^a),\\\\
\ln\mathcal{L}(\alpha)&=\sum_i \ln p(\log M_i|\alpha),
\end{aligned}
\end{equation}
where $a=1-\alpha$, $M_{\rm min}=9.6\ \msun$, and $M_{\rm max}=100\ \msun$. See Appendix \ref{sec:appendix_likelihood} for more details.

We repeated the mass inference, sampling and fitting procedure for 100 random seeds, finally obtaining a distribution of 100 best estimates for $\alpha$. We took the median and 16-th/84-th percentiles of this distribution as our final $\alpha$ estimate, $\langle\alpha\rangle$.

In the next section, we present the outcome of our synthetic test for a set of true Pop III IMF slopes. For each, we quantified the bias $\Delta\alpha=\langle\alpha\rangle-\alpha_{\rm true}$, and investigated its causes, including model degeneracy and discreteness. We then employed these results to provide a bias-corrected Pop III IMF estimate.

\section{Results}\label{sec:results}

\subsection{Methodology test}\label{sec:results_meth_test}

\begin{figure}
\centering
\includegraphics[width=\columnwidth]{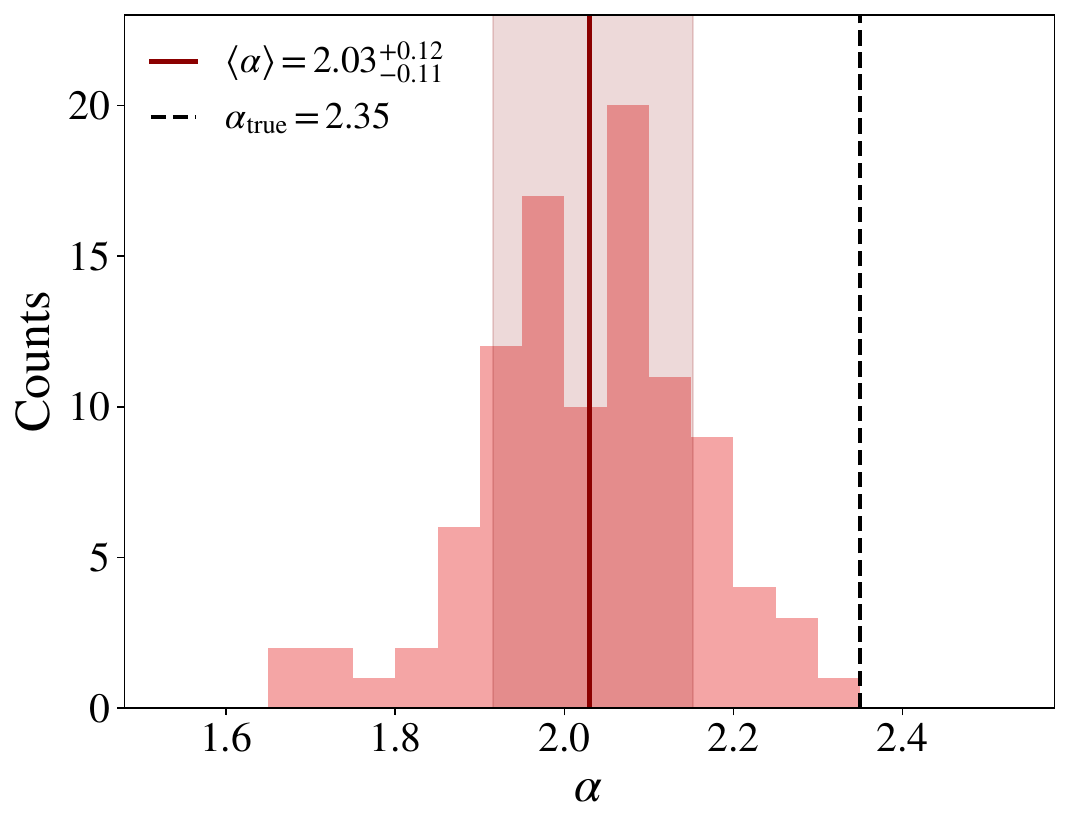}
\caption{Distribution of Pop III IMF slopes recovered after 100 random realizations in our synthetic test, for a true slope of $\alpha_{\rm true}=2.35$ (dashed-black line). The median and 16-th/84-th percentiles are also shown (red line and band), representing our final $\langle\alpha\rangle$ estimate.}
\label{fig:alphas_distribution_235}
\end{figure}

Fig.~\ref{fig:alphas_distribution_235} shows the distribution of inferred $\alpha$ values, with the corresponding median and 16-th/84-th percentiles, that we get after running our synthetic test over a mock sample of 100 EMP stars, for a Salpeter-like $\alpha_{\rm true}=2.35$. In this case, we find that the methodology underestimates the true Pop III IMF slope, with a final estimate of $\langle\alpha\rangle=2.03^{+0.12}_{-0.11}$, corresponding to a bias $\Delta\alpha=-0.32$ with respect to the true value.

In order to identify the origin of such a bias, we investigated two potential causes. First, we studied the effect of model discreteness on our results. Indeed, despite being the most complete to date, the HW12 models are available for a discrete grid of progenitor properties, namely 126 ZAMS masses from 9.6 to $100\ \msun$, 10 explosion energies from 0.3 to 10 B (with B=$10^{51}$ erg), and 14 mixing fractions from 0 to $\sim 0.25$. Moreover, these values are not homogeneously distributed. For example, the mass grid is more densely populated in the lower range of values, with a bin width of $0.1\ \msun$, while it gets progressively thinner at increasing values, with a bin width of $5\ \msun$ above $45\ \msun$. This discreteness can potentially affect the inferred properties of the Pop III progenitors of EMP stars \citep[e.g.,][]{Magg_2020}, and should thus be taken into account. As described in Appendix \ref{sec:appendix_model_discreteness}, after sampling 100 HW12-grid masses from a true Salpeter-like IMF, we found that the model discreteness does not significantly affect the slope estimate on a statistical level, with a recovered slope over 100 random seeds of $\langle\alpha\rangle=2.30^{+0.19}_{-0.18}$, safely consistent with the true value of 2.35.

\begin{figure*}
\centering
\begin{subfigure}[b]{0.32\textwidth}
    \centering
    \includegraphics[width=\textwidth]{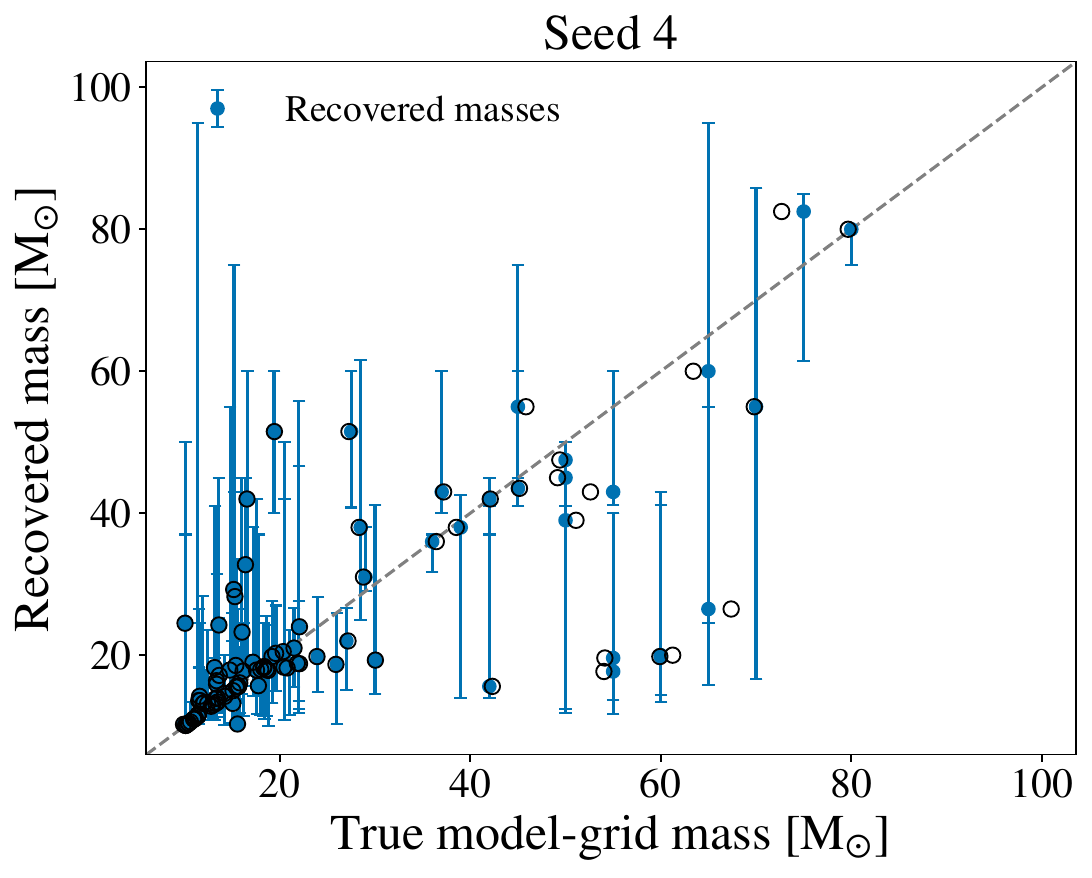}
\end{subfigure}\hfill
\begin{subfigure}[b]{0.32\textwidth}
    \centering
    \includegraphics[width=\textwidth]{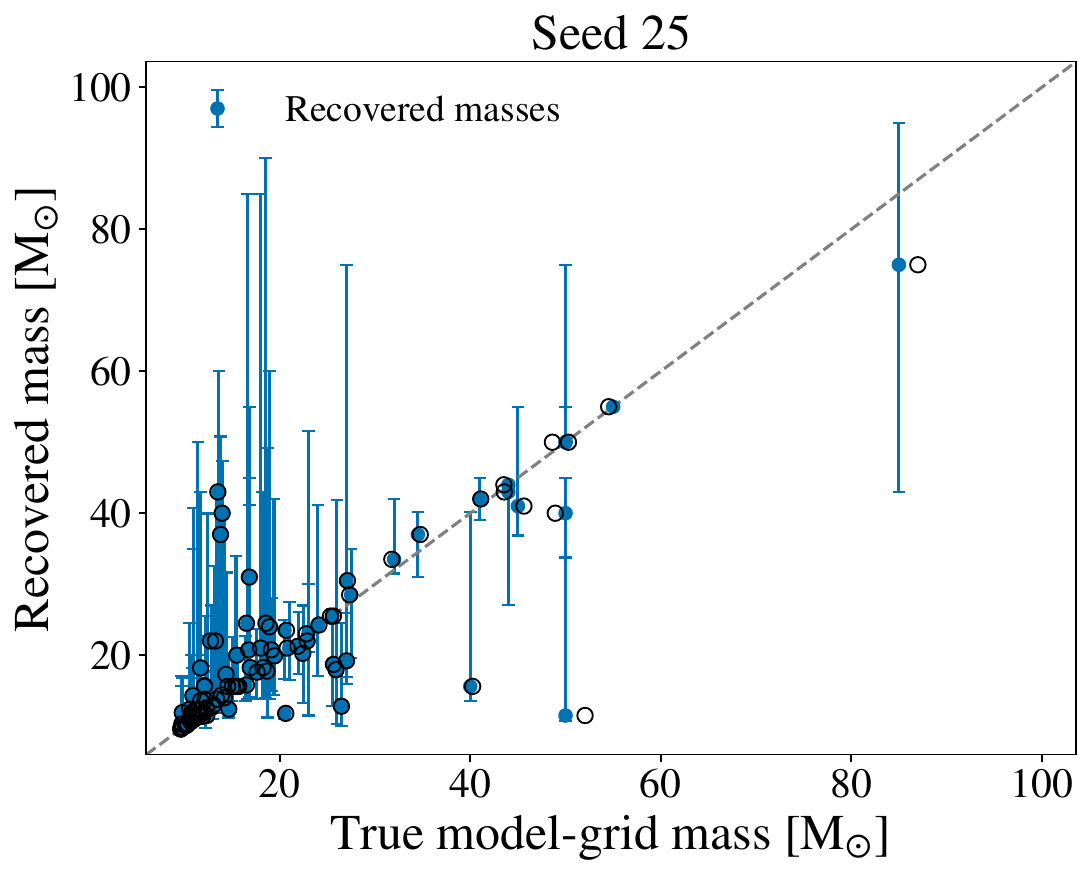}
\end{subfigure}\hfill
\begin{subfigure}[b]{0.32\textwidth}
    \centering
    \includegraphics[width=\textwidth]{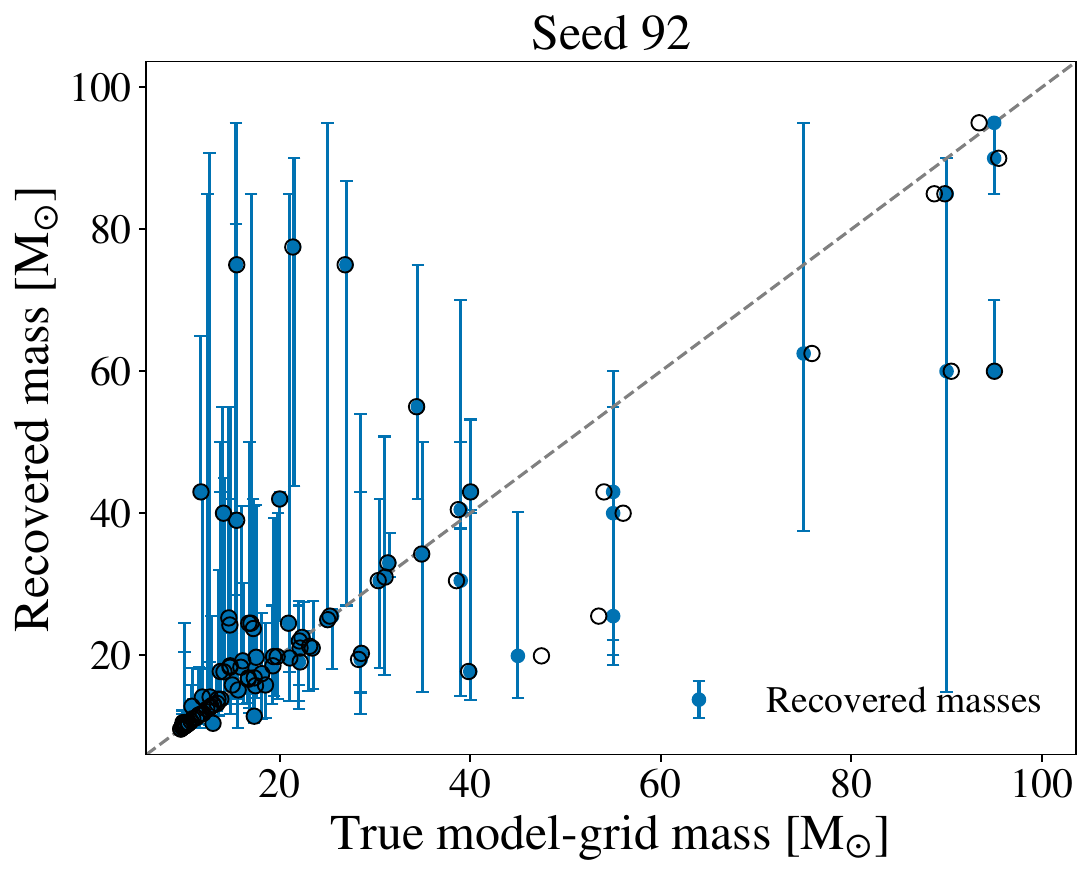}
\end{subfigure}
\caption{Recovered $M_{\rm ZAMS}$ from \texttt{STARFIT} after applying our synthetic test on 100 mock EMP stars, as a function of the ``true'' values from the HW12 grid. We show results for our no-dilution case and $\alpha_{\rm true}=2.35$. Empty-black circles indicate the $M_{\rm ZAMS}$ values initially drawn from the true IMF. Blue circles show the median values of the recovered $M_{\rm ZAMS}$ distributions, while error bars bracket the 16-th and 84-th percentiles.}
\label{fig:model_degeneracy}
\end{figure*}

Next, we focused on the degeneracies in the theoretical yields from the HW12 models, a well-known issue that is common to all stellar nucleosynthesis models. Namely, models with different physical properties can produce similar abundance patterns, so that, considering also measurement uncertainties, a given set of abundances can be well matched by multiple theoretical models. Fig.~\ref{fig:model_degeneracy} shows the Pop III progenitor masses recovered by \texttt{STARFIT}, as a function of the ``true'' masses, for the synthetic test with $\alpha_{\rm true}=2.35$, and for three example random seeds. Empty black circles indicate the masses initially drawn from the true IMF, for reference, while the blue circles show the corresponding nearest values in the HW12 grid (see Sect.~\ref{sec:methods_synthetic_test}). The y-axis instead shows the median value of the distribution of \texttt{STARFIT} best-fit masses, with uncertainties bracketing the 16-th to 84-th percentiles. We note that these error bars only show the difference between the lowest- and highest-mass solutions, while they do not convey the granularity of the best-fit mass distributions (namely that there can be large mass intervals within the error bars where there are no solutions; see Fig.~\ref{fig:mass_histograms} in Appendix \ref{sec:appendix_mass_histograms}). Nonetheless, this figure allows to appreciate the severity of the model degeneracy. While most solutions cluster at the low-mass end, with dispersions $\lesssim 20\ \rm M_{\rm \odot}$, some error bars can cover a range of up-to $\gtrsim 80\ \msun$. One can also note a tendency of overestimating the progenitor mass at lower values, while an opposite trend appears going to higher and higher true masses. This is largely due to the fact that different unique combinations of mass-energy-mixing result in similar yields. See \cite{Zhang_2026} for a detailed study of this degeneracy and its consequences for the Pop III progenitor mass inference.

\begin{figure}
\centering
\includegraphics[width=\columnwidth]{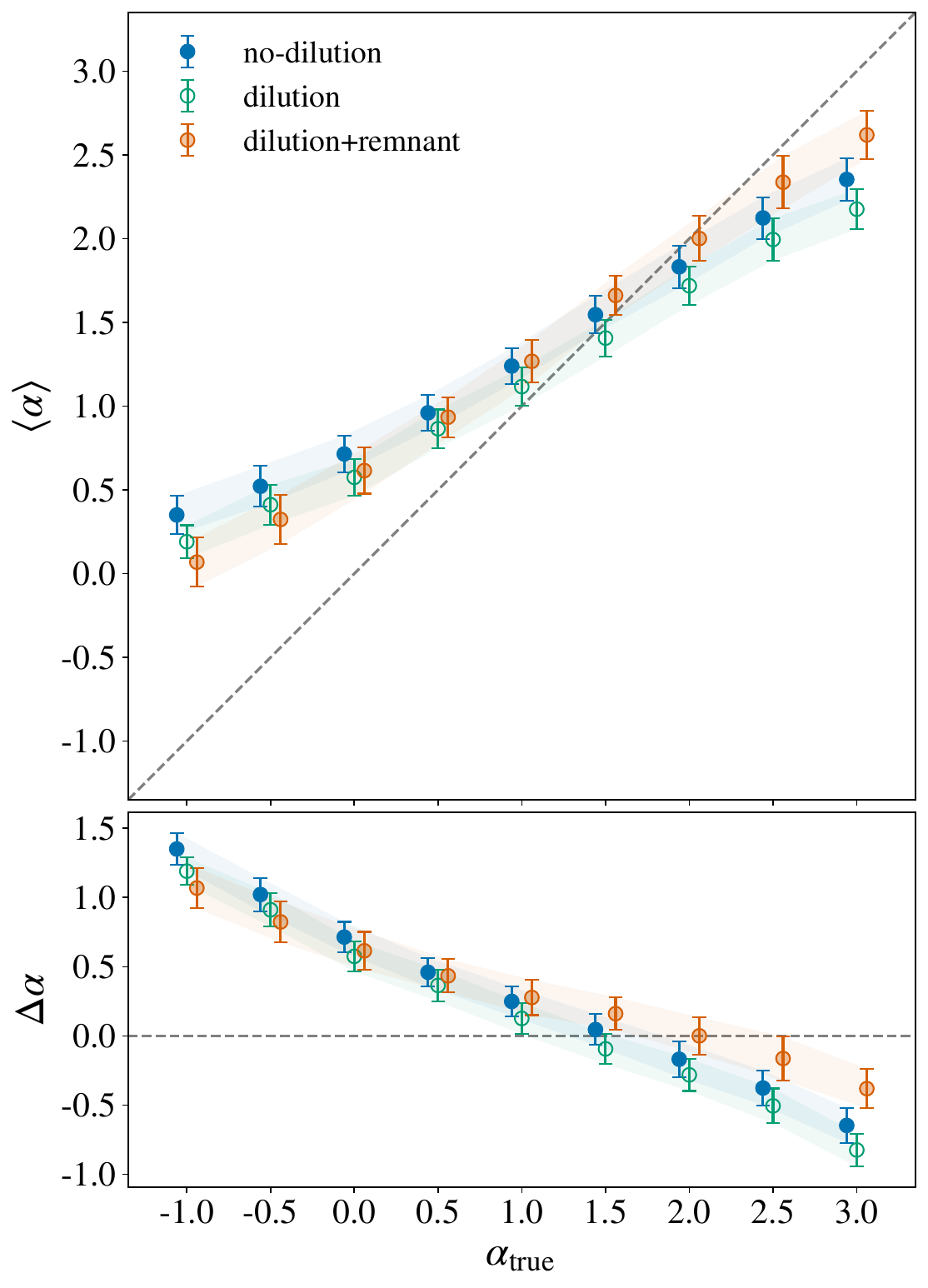}
\caption{Recovered Pop III IMF slope, $\langle\alpha\rangle$, from our synthetic test, as a function of $\alpha_{\rm true}$. We show the no-dilution case (filled-blue circles), the case with minimum-dilution condition (empty-green circles), and the case with both minimum-dilution and remnant-mass conditions (faded-red circles). Bars and bands indicate the corresponding uncertainties. Note that a small scatter was applied to the markers in order to reduce superposition.}
\label{fig:bias_vs_alpha}
\end{figure}

In order to study the dependence of this bias on the assumed Pop III IMF slope, and generalize our results, we repeated the synthetic test for a set of different values for this quantity, $\alpha_{\rm true}=[-1.0,\, -0.5,\, 0.0,\, 0.5,\, 1.0,\, 1.5,\, 2.0,\, 2.5,\, 3.0]$. In Fig.~\ref{fig:bias_vs_alpha}, we show the recovered slope estimates, $\langle\alpha\rangle$, as a function of $\alpha_{\rm true}$. Filled-blue circles indicate our no-dilution case, while empty-green and faded-red circles show the results when accounting for minimum-dilution and remnant-mass criteria, respectively (see Sects.~\ref{sec:results_minimum_dilution} and \ref{sec:discussion_explodability} for a description of the latter two cases). Table \ref{tab:bias_vs_alpha} reports the corresponding values. Focusing for now on the no-dilution case, we found that our methodology is able to retrieve the correct slope for $\alpha_{\rm true}$ around 1.5, with $\langle\alpha\rangle$ compatible with the true slope. On the other hand, a more and more significant bias $\Delta\alpha$ is introduced moving to both higher and lower $\alpha_{\rm true}$ values, although with different sign. In particular, $\Delta\alpha<0$ for $\alpha_{\rm}>1.5$, i.e., the recovered slope underestimates the true value, while the opposite is true at $\alpha_{\rm true}<1.5$. At $\alpha_{\rm true}=2.0$, the bias is $|\Delta\alpha|=0.17$, slightly larger than the $\langle\alpha\rangle$ uncertainty of 0.13 which stems from the stochastic sampling of 100 synthetic Pop III progenitors. It further increases to $|\Delta\alpha|=0.38$ for $\alpha_{\rm true}=2.5$, and to $|\Delta\alpha|=0.65$ for $\alpha_{\rm true}=3.0$. The result of $\Delta\alpha=-0.32$ presented above for $\alpha_{\rm true}=2.35$, and that we do not show in Fig.~\ref{fig:bias_vs_alpha} to avoid overcrowding, is in line with these findings. The trend is roughly reflected at lower $\alpha_{\rm true}$ values, with, e.g., $\Delta\alpha=0.24$ for $\alpha_{\rm true}=1.0$, and $\Delta\alpha=0.71$ for $\alpha_{\rm true}=0.0$. At even lower values, $\alpha_{\rm true}=-0.5$ and -1, the bias becomes even more severe, with $\Delta\alpha=1.02$ and 1.35 respectively.

The reason for this trend can be found in the interplay between the shape of the IMF for different $\alpha_{\rm true}$ values and the effect of model degeneracy. For $\alpha_{\rm true}>1.5$, corresponding to more bottom-heavy Pop III IMFs, the model degeneracy tends to overpopulate the high-mass end with respect to the assumed true IMF. As a consequence, the recovered slope gets underestimated. The opposite happens for $\alpha_{\rm true}<1.5$, i.e., more top-heavy IMFs, where it is the low-mass end that gets overpopulated by the model degeneracy, leading to an overestimation of $\langle\alpha\rangle$ with respect to the true value. A balance arises around $\alpha_{\rm true}=1.5$, for which the effect of model degeneracy spreads roughly equally throughout the whole mass range.

\begin{table*}
\centering
\renewcommand{\arraystretch}{1.0}
\setlength{\tabcolsep}{10pt}
\begin{tabular}{|F|V|V|V|V|V|V|}
\hline
\T & \multicolumn{2}{c|}{\T no-dilution} & \multicolumn{2}{c|}{\T dilution} & \multicolumn{2}{c|}{\T dilution+remnant} \\
\hline
\T $\alpha_{\rm true}$ & \T $\langle\alpha\rangle$ & \T $\Delta\alpha$ & \T $\langle\alpha\rangle$ & \T $\Delta\alpha$ & \T $\langle\alpha\rangle$ & \T $\Delta\alpha$ \\
\hline
\T $-1.00$ & \T $0.35\pm0.12$ & \T $+1.35$ & \T $0.19\pm0.10$ & \T $+1.19$ & \T $0.07\pm0.15$ & \T $+1.07$ \\
\hline
\T $-0.50$ & \T $0.52\pm0.12$ & \T $+1.02$ & \T $0.41\pm0.12$ & \T $+0.91$ & \T $0.32\pm0.15$ & \T $+0.82$ \\
\hline
\T $0.00$ & \T $0.71\pm0.11$ & \T $+0.71$ & \T $0.58\pm0.11$ & \T $+0.58$ & \T $0.62\pm0.14$ & \T $+0.62$ \\
\hline
\T $0.50$ & \T $0.96\pm0.10$ & \T $+0.46$ & \T $0.87\pm0.12$ & \T $+0.37$ & \T $0.93\pm0.12$ & \T $+0.43$ \\
\hline
\T $1.00$ & \T $1.24\pm0.11$ & \T $+0.24$ & \T $1.12\pm0.11$ & \T $+0.12$ & \T $1.27\pm0.13$ & \T $+0.27$ \\
\hline
\T $1.50$ & \T $1.55\pm0.11$ & \T $+0.05$ & \T $1.41\pm0.11$ & \T $-0.09$ & \T $1.66\pm0.12$ & \T $+0.16$ \\
\hline
\T $2.00$ & \T $1.83\pm0.13$ & \T $-0.17$ & \T $1.72\pm0.12$ & \T $-0.28$ & \T $2.00\pm0.13$ & \T $+0.00$ \\
\hline
\T $2.35$ & \T $2.03\pm0.13$ & \T $-0.32$ & \T $1.89\pm0.13$ & \T $-0.46$ & \T $2.25\pm0.13$ & \T $-0.10$ \\
\hline
\T $2.50$ & \T $2.12\pm0.12$ & \T $-0.38$ & \T $1.99\pm0.13$ & \T $-0.51$ & \T $2.34\pm0.16$ & \T $-0.16$ \\
\hline
\T $3.00$ & \T $2.35\pm0.13$ & \T $-0.65$ & \T $2.18\pm0.12$ & \T $-0.82$ & \T $2.62\pm0.14$ & \T $-0.38$ \\
\hline
\end{tabular}
\caption{Recovered Pop III IMF slope, $\langle\alpha\rangle$, and bias, $\Delta\alpha = \langle\alpha\rangle - \alpha_{\rm true}$, as a function of $\alpha_{\rm true}$, for the three cases considered.}
\label{tab:bias_vs_alpha}
\end{table*}

\subsection{Pop III IMF estimation}

The results presented above allowed us to finally infer a bias-corrected estimate of the Pop III IMF. To this aim, we applied our machinery to the real catalogue of EMP stars from \cite{Koutsouridou_2025}. After performing the sample selection in [Fe/H] and baseline abundances as outlined in Sect.~\ref{sec:methods_EMPselection}, and after applying the $\chi_{\nu}^2<3$ cut on the \texttt{STARFIT} solutions, we ended up with abundances for 99 EMP stars. 

\begin{figure*}
\centering
\includegraphics[width=\textwidth]{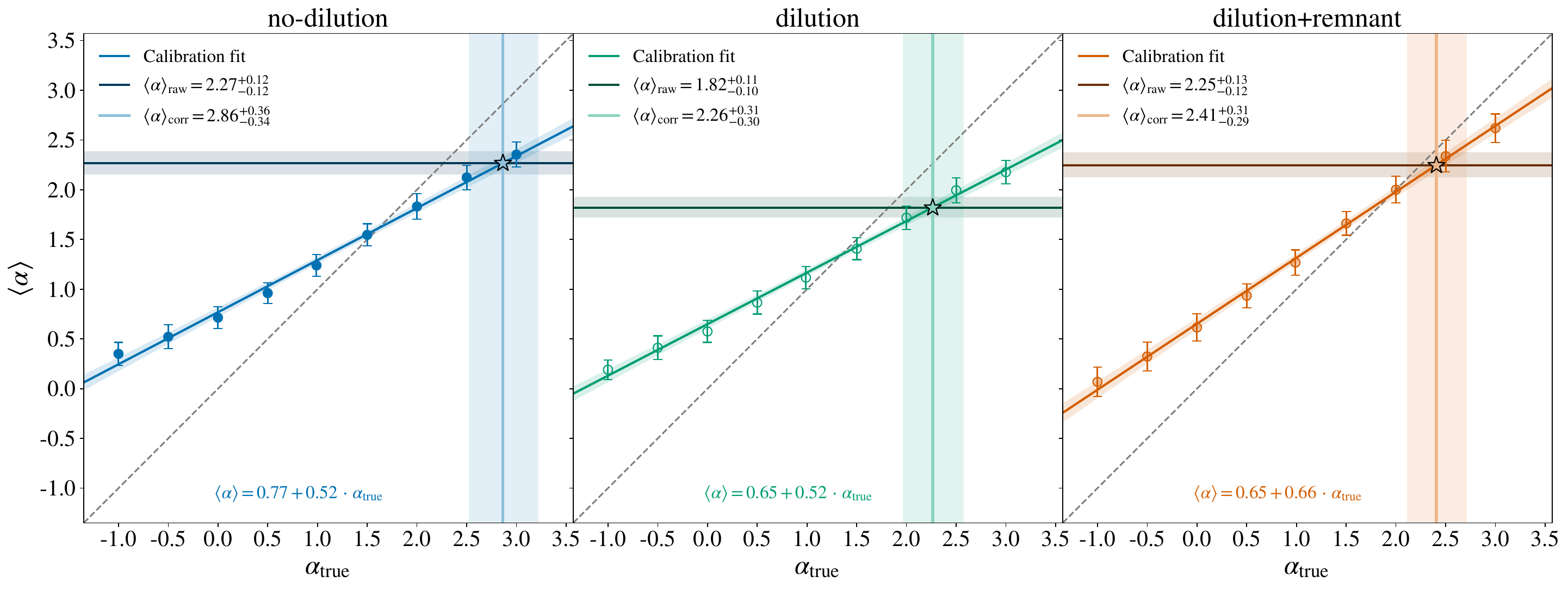}
\caption{Raw and bias-corrected Pop III IMF slope estimates for our no-dilution, dilution, and dilution+remnant cases (horizontal and vertical lines with bands in the left, middle, and right panels, respectively). Markers show the $\langle\alpha\rangle-\alpha_{\rm true}$ results from Fig.~\ref{fig:bias_vs_alpha}, while we report the linear fits employed to convert $\langle\alpha\rangle_{\rm raw}$ to $\alpha_{\rm corr}$ as solid lines with uncertainty bands, and as text in the corresponding color.}
\label{fig:alpha_inversion}
\end{figure*}

We obtained an uncorrected Pop III IMF slope of $\langle\alpha\rangle_{\rm raw}=2.27\pm 0.12$. In order to correct for the methodology bias, we linearly fitted the relation $\langle\alpha\rangle=a+b\cdot\alpha_{\rm true}$, for the no-dilution case in Fig.~\ref{fig:bias_vs_alpha}, finding $a=0.77$ and $b=0.52$. By inverting this relation, we finally inferred a bias-corrected estimate of $\langle\alpha_{\rm corr}\rangle=2.86^{+0.36}_{-0.34}$, as shown in the left panel of Fig.~\ref{fig:alpha_inversion}. The bias correction shifts the estimate upwards, as a consequence of the fact that solutions are underestimated for $\alpha>1.5$, as described above. Moreover, the estimate uncertainties are enlarged, reflecting the wider range of $\alpha_{\rm true}$ values that can explain the recovered $\langle\alpha\rangle$ estimate.

\begin{table*}
\centering
\renewcommand{\arraystretch}{1.0}
\setlength{\tabcolsep}{10pt}
\begin{tabular}{|F|W|W|W|}
\hline
\T & \T no-dilution & \T dilution & \T dilution+remnant \\
\hline
\T $a$ & \T $0.77$ & \T $0.65$ & \T $0.65$ \\
\hline
\T $b$ & \T $0.52$ & \T $0.52$ & \T $0.66$ \\
\hline
\T $\langle\alpha\rangle_{\rm raw}$  & \T $2.27^{+0.12}_{-0.12}$ & \T $1.82^{+0.11}_{-0.10}$ & \T $2.25^{+0.13}_{-0.12}$ \\
\hline
\T $\langle\alpha\rangle_{\rm corr}$ & \T $2.86^{+0.36}_{-0.34}$ & \T $2.26^{+0.31}_{-0.30}$ & \T $2.41^{+0.31}_{-0.29}$ \\
\hline
\end{tabular}
\caption{Linear calibration and bias-corrected IMF slope for the three cases considered. The coefficients $a$ and $b$ are those of the linear relation $\langle\alpha\rangle = a + b\cdot\alpha_{\rm true}$ fitted to the mock calibration for each case. The last two rows give the slope recovered from the real sample, $\langle\alpha\rangle_{\rm raw}$, and its value after inverting the calibration, $\langle\alpha\rangle_{\rm corr}$. Uncertainties are the 16-th and 84-th percentiles.}
\label{tab:alpha_estimates}
\end{table*}

\subsection{Minimum dilution}\label{sec:results_minimum_dilution}

As described in Sect.~\ref{sec:methods}, \texttt{STARFIT} accounts for the dilution of SN ejecta in the ISM via a dilution factor, $f_{\rm dil}$, when fitting theoretical yields to observed abundances. While \texttt{STARFIT} does not impose any specific constraint on $f_{\rm dil}$, \cite{Magg_2020} showed how considering a physically-motivated condition on the maximum ISM mass a SN can mix with, can significantly affect the abundance-fitting outcome.

In an effort to refine the methodology, we implemented the minimum-dilution condition from \cite{Magg_2020}. Namely, we required that the \texttt{STARFIT} solutions satisfy $M_{\rm dil}=M_{\rm ej}/10^{f_{\rm dil}}\geq M_{\rm dil, min}$, where $M_{\rm dil,min} = 1.9\times10^{4}\,{\rm M_{\odot}}\; E_{51}^{0.96}\, n_{0}^{-0.11}$ is the minimum dilution mass ($n_0=1\,\rm cm^{-3}$ is the ISM nucleon number density; Eq.~2 in \cite{Magg_2020}), and $M_{\rm ej}$ was computed as the difference between the ZAMS mass and the remnant mass from the HW12 models\footnote{This implicitly assumes that the star only loses mass in the SN explosion, since stellar winds and other mass-loss processes are expected to be negligible in zero-metallicity stars.}. We imposed this condition both when building the $M$-$E_{51}$-$X$ grid (see Sect.~\ref{sec:methods_grid}), and when performing the synthetic test, for consistency. The number of EMP stars in the sample reduces to 92, as the other 7 stars had no progenitor fit that did not violate the minimum-dilution criterion. This represents our fiducial case, since we regard the \cite{Magg_2020} minimum-dilution treatment as robust. Fig.~\ref{fig:bias_vs_alpha} shows the $\langle\alpha\rangle-\alpha_{\rm true}$ relation that we get when accounting for minimum dilution, in comparison to the no-dilution case presented above. As one can see, the minimum-dilution condition has the effect of shifting all $\langle\alpha\rangle$ estimates downwards, in a roughly uniform fashion across the whole $\alpha_{\rm true}$ range. 

The reason can be found in the two classes of solutions rejected by the minimum-dilution condition: the first class exhibits low progenitor masses, $M_{\rm ZAMS}\lesssim10-15\ \msun$, and high explosion energies, $E_{51}\gtrsim 3$; the second class instead distributes to higher progenitor masses, mostly up to $M_{\rm ZAMS}\sim 40\ \msun$, and lower explosion energies, $E_{51}\lesssim 1.8$ (see also Fig.~\ref{fig:grid_ME_dilexpl} and the next section). In the former case, $M_{\rm dil, min}$ is increased by the high explosion energies, while $M_{\rm ej}$ is reduced due to the low progenitor $M_{\rm ZAMS}$. In the latter, $M_{\rm dil, min}$ is suppressed due to the low explosion energies, however so is $M_{\rm ej}$, for the same reason, despite the higher progenitor masses. As a result, in both cases $M_{\rm dil}$ turns out to be lower than $M_{\rm dil, min}$, and the solution gets rejected. Since it is mostly solutions with $M_{\rm ZAMS}\lesssim 40\ M_{\odot}$ that are rejected, the high-mass end is favored, and all $\langle\alpha\rangle$ estimates are suppressed, corresponding to slightly more top-heavy IMFs.

The middle panel of Fig.~\ref{fig:alpha_inversion} shows the final Pop III IMF slope estimate we get for the case with minimum-dilution condition, after applying our machinery on the real EMP sample and correcting for the bias as described above. We find an uncorrected estimate of $\langle\alpha\rangle_{\rm raw}=1.82^{+0.11}_{-0.10}$, and a predicted relation between recovered and true slope of $\langle\alpha\rangle=0.65+0.52\cdot\alpha_{\rm true}$. From the latter, we finally obtain a bias-corrected estimate of $\langle\alpha\rangle_{\rm corr}=2.26^{+0.31}_{-0.30}$, highly compatible with a Salpeter-like slope, and marginally consistent with our no-dilution case.

\section{Discussion}\label{sec:discussion}

\subsection{Remnant-mass condition}\label{sec:discussion_explodability}

In the HW12 grid, all SN progenitors are exploded -- at variable $E_{51}$ -- using the piston-driven method \citep{Woosley1995}. However not all massive stars are expected to successfully explode as SNe, instead ending their lives as ``failed'' SNe with the formation of a BH remnant (e.g., \citealt{Zhang_2008,O_Connor_2011,Ertl_2016,Muller_2016,Ebinger_2020,Pejcha_2020,Boccioli_2023,Boccioli_2024,Hartwig_2023,Maltsev_2025,Pollin_2026}; see also \citealt{Heger_2023} and references therein). \cite{Jiang_2024,Jiang_2025} showed how accounting for a condition on the remnant mass can significantly affect the results of EMP abundance fitting and Pop III IMF inference, by strongly reducing the parameter space, and removing solutions with unrealistic abundances. 

We explored how our results are affected by implementing the remnant-mass criterion from \cite{Jiang_2024,Jiang_2025}, on top of the minimum-dilution condition presented in Sect.~\ref{sec:results_minimum_dilution}. This criterion is based on \cite{Zhang_2008}, and it was shown to be consistent with the results from EMP abundance fitting \citep{Jiang_2024,Jiang_2025}. The authors assumed that a star successfully explodes as SN only if its remnant does not exceed the limiting baryonic mass $M_{\rm bary}=M_{\rm grav}[1-7.38\times 10^{-2}(M_{\rm grav}/\msun)]^{-1}$, where $M_{\rm grav}$ is the maximum gravitational mass of a non-rotating neutron star \citep[NS;][]{Zhang_2008}. If this condition is not satisfied, fallback is so strong that the central object collapses into a BH, and the SN is assumed to not contribute to chemical enrichment. They adopted $M_{\rm grav}=2.17\ \msun$, based on the multi-messenger detection of the double-NS merger GW170817 \citep{Margalit_2017}. See Appendix \ref{sec:appendix_explodability} for more details on the implementation of this criterion in our work. After imposing both minimum-diluion and remnant-mass conditions, we ended up with a sample of 82 EMP stars, as 10 of the previously considered EMP stars had no progenitor that fulfilled the remnant-mass criterion.

Fig.~\ref{fig:grid_ME_dilexpl} shows the $M_{\rm ZAMS}$-$E_{51}$ grid that we obtained by imposing both conditions on minimum dilution and remnant mass. By comparing with Fig.~\ref{fig:grid_ME}, one can clearly see that all solutions with $M_{\rm ZAMS}\gtrsim 13\ \msun$, and below an energy threshold that increases with $M_{\rm ZAMS}$, are completely removed. Such solutions indeed exhibit remnant masses above the $M_{\rm bary}$ limit, thus violating the remnant-mass condition (see also Fig.~6 in \cite{Heger_2010}, or Fig.~7 in \cite{Jiang_2025}). The missing solutions at $M\lesssim 13\ \msun$ are instead due to the minimum-dilution condition, with all those with $M_{\rm ZAMS}\sim 10\ \msun$ and $E_{51}\geq 2.4$ completely disappearing (see Sect.~\ref{sec:results_minimum_dilution}).

As can be seen in Fig.~\ref{fig:bias_vs_alpha} and Table \ref{tab:bias_vs_alpha}, adding the remnant-mass condition on top of the minimum-dilution one improves the bias in the recovered Pop III IMF slope for most $\alpha_{\rm true}$ values. In particular, all $\langle\alpha\rangle$ estimates between $\alpha_{\rm true}=2.0$ and 2.5 are now consistent with the true value. For instance, for Salpeter-like $\alpha_{\rm true}=2.35$ we found a bias of $\Delta\alpha=-0.10$, as opposed to $\Delta\alpha=-0.32$ and -0.46 for the no-dilution and minimum-dilution cases, respectively. This is a consequence of the reduced parameter space, which alleviates the model degeneracy, in confirmation of the \cite{Jiang_2025} results. We finally got an uncorrected estimate of $\langle\alpha\rangle_{\rm raw}=2.25^{+0.13}_{-0.12}$, a fitted relation of $\langle\alpha\rangle=0.65+0.66\cdot\alpha_{\rm true}$, and a bias-corrected estimate of $\langle\alpha\rangle_{\rm corr}=2.41^{+0.31}_{-0.29}$, as shown in the right panel of Fig.~\ref{fig:alpha_inversion}. The final estimate is consistent with the one we obtained for the fiducial, minimum-dilution case.

Overall, we confirmed that adopting a remnant-mass condition can alleviate the model degeneracy, and reduce the bias in Pop III IMF estimation. However, we caution that the physics of massive-star explodability is much more complex. While remnant conditions such as the \cite{Jiang_2024,Jiang_2025} one can serve as a useful proxy, this ignores cases where moderate fallback leads to both significant supernova ejecta and black hole formation. See Sect.~\ref{sec:caveats} for further discussion.

\subsection{Comparison with previous works}\label{sec:comparison}

During the last decade, previous works provided Pop III IMF constraints by fitting EMP stellar abundances with Pop III SN yields \citep{Fraser_2017,Ishigaki_2018,Jiang_2024,Jiang_2025}. In this section, we present a comparison with these works, with the aim of assessing how different methodological choices and/or physical assumptions influence our results (see Appendix \ref{sec:appendix_comparison} for further details). The main novelty of the present work consists in providing a synthetic test of the methodology, which is essential in order to evaluate the several biases strongly affecting the results, and was lacking until now.
 
As explained in Sect.~\ref{sec:methods}, in this work we started from the methodology of \cite{Fraser_2017}. In particular, we adopted a Monte Carlo approach based on abundance perturbations. However they considered a sample of 53(29) EMP stars before(after) the $\chi_{\nu}^2<3$ cut, compared to our 131(99) EMP sample. Moreover, while we directly fitted the differential mass distributions via an unbinned MLE method, they fitted cumulative mass distributions (CDFs) to infer the Pop III IMF. They also kept $M_{\rm min}$ and $M_{\rm max}$ as free parameters, instead of fixing them to the boundaries of the HW12 mass grid as we did. As one can see in the left panel of Fig.~\ref{fig:meth_comparison}, the results of our synthetic test do not change significantly when fitting mass CDFs, nor when including $M_{\rm min}$ and $M_{\rm max}$ in the fit. This explains the consistency of their inferred Pop III IMF slope of $2.35^{+0.29}_{-0.24}$ with our raw $\langle\alpha\rangle_{\rm raw}=2.27\pm 0.12$, that we got in the no-dilution case\footnote{Note that we compared to our bias-uncorrected, no-dilution-case estimate since the \cite{Fraser_2017} result does not account for their methodology biases, and they did not consider minimum-dilution nor remnant-mass conditions.}. We stress though how our richer EMP sample roughly halves the estimate uncertainties, showing the importance of increasing the numbers of observed EMP stars for constraining the Pop III IMF. Moreover, as shown in Fig.~\ref{fig:meth_comparison_mmin_mmax}, we found that the perturbations+CDF methodology systematically underestimates $M_{\rm min}$ and overestimates $M_{\rm max}$, with the latter parameter strongly diverging for $\alpha_{\rm true}\gtrsim 2$. These findings motivated our choice to adopt an unbinned MLE fitting method, and to fix $M_{\rm min}$ and $M_{\rm max}$.
 
\cite{Ishigaki_2018} instead considered a sample of $\sim 200$ EMP stars, by adopting a higher metallicity cut of $\rm [Fe/H]<-3$ compared to $\rm [Fe/H]=-3.5$ as in \cite{Fraser_2017} and this work. As shown, e.g., in \cite{Koutsouridou_2025}, and mentioned in Sect.~\ref{sec:methods_EMPselection}, EMP stars with $\rm [Fe/H]\gtrsim -3.5$ might be contaminated by SNe from later stellar generations than Pop III. \cite{Ishigaki_2018} described their best-fit masses with a log-normal distribution centered at $\sim25$--$27\,M_\odot$, rather than a power law, so that their result cannot be directly compared to a slope. However, they only considered five Pop III progenitor masses, so their result was built on a discrete grid whose binning bias was not analysed in detail.

For the last comparison, we focused on the most recent among the \cite{Jiang_2024, Jiang_2025} papers. \cite{Jiang_2025} restricted their analysis to homogeneous samples of EMP stars, thus amounting to 40 EMP abundances. Moreover, differently from us, they followed a Bayesian approach to obtain distributions of Pop III progenitor masses, and fitted CDFs of the inferred masses to constrain the Pop III IMF slope. \cite{Jiang_2025} also incorporated the remnant-mass criterion by \cite{Zhang_2008}, and additionally imposed two ``islands of explodability'' in the $[10,15]\, \msun$ and $[30,40]\, \msun$ ZAMS mass ranges (see \cite{Jiang_2025} and references therein). As described in Sect.~\ref{sec:discussion_explodability}, we explored the same remnant-mass condition, but did not consider their explodability windows, since we did not find them within our own EMP sample. The Pop III IMF slope of $0.54\pm0.04$ found by \cite{Jiang_2025} is significantly lower than our estimate, corresponding to a top-heavy Pop III IMF. We found the difference with \cite{Jiang_2025} to be mostly due to their employment of Bayesian posteriors, and to the strong assumption they make on the explodability windows (see Appendix \ref{sec:appendix_comparison}). As shown in the right panel of Fig.~\ref{fig:meth_comparison}, adopting Bayesian posteriors with our unbinned MLE method enhances the bias for high $\alpha_{\rm true}$, while also using mass CDFs leads to a factor of $2-3$ larger $\langle\alpha\rangle$ uncertainties, albeit somewhat reducing the bias at low $\alpha_{\rm true}$. In the latter case, $\langle\alpha\rangle$ saturates at low and high $\alpha_{\rm true}$ values, thus limiting the true-slope recovery power in those ranges. Forcing the \cite{Jiang_2025} explodability islands onto this framework results in $\langle\alpha\rangle\lesssim -2$ for $\alpha_{\rm true}\leq 0.5$, and it strongly increases both bias and uncertainties at higher $\alpha_{\rm true}$. According to the latter result, a Jiang-like raw estimate of $\langle\alpha\rangle=0.54\pm0.04$ would correspond to a wide range of $\alpha_{\rm true}$ values from roughly 1.4 up to 3.0, which includes our estimate. While this could indicate a compatibility between our results and those of \cite{Jiang_2025}, we caution that here we considered a synthetic sample of 100 EMP stars, that does not describe their homogeneous 40-EMP stars sample. Adopting a Jiang-like EMP sample does not significantly alter these results.

This comparison shows how our Monte Carlo-based approach, comprising abundance perturbations and unbinned-MLE fitting, is preferable to contain both bias and uncertainties in the Pop III IMF slope estimate. It further suggests that only a fully hierarchical Bayesian approach could further improve the methodology, an aspect that we will explore in a future work. Whatever the methodology bias is, our novel synthetic test allows to robustly quantify it, and to finally infer a corrected Pop III IMF estimate.

\subsection{Caveats}\label{sec:caveats}

In this paper we tested the methodology to constrain the Pop III IMF. Our intent was to keep the framework as simple as possible, limiting the number of assumptions to the minimum; prove that it is reliable; and show that it can lead to a robust Pop III IMF determination, accounting for the existing biases. In a follow-up work, we intend to extend this framework on several fronts, as described below. 

As explained in Sect.~\ref{sec:methods}, we assumed mono-enrichment, i.e., a one-to-one correspondence between each EMP star and the Pop III star that enriched it. However, local EMP stars are likely to have been enriched by multiple Pop III explosions, and their abundances might thus carry the imprints of more than one Pop III progenitor. Methods already exist for assessing if an EMP star is likely to be mono-enriched or not: the work by \cite{Hartwig_2023} with the EMu-C code indicates that only roughly 30\% of EMP stars are truly mono-enriched, based on their abundance ratios. In the follow-up work, we will also include multi-enrichment, by matching the EMP abundances to theoretical yields of multiple Pop III models and assessing their relative contribution with \texttt{STARFIT}.

In this work, we considered Pop III progenitors up to $M_{\rm ZAMS}=100\ \msun$, thus effectively only accounting for enrichment by CCSNe, according to the zero-metallicity models by \cite{Heger_2010}. Indeed, we did not find in the \cite{Koutsouridou_2025} sample any EMP star compatible with mono-enrichment by a (pulsational)PISNe, from Pop III stars with $M_{\rm ZAMS}>100\ \msun$ \citep{Heger_2002}. This is a common result, confirming the difficulties of the stellar archaeology community in finding confident PISN descendants in the local Universe (e.g., \cite{Aoki_2014,Salvadori_2019,Aguado_2023,Koutsouridou_2024,Thibodeaux_2024}). However, the extension of our framework to multi-enrichment will also allow to account for Pop III (pulsational)PISN progenitors, possibly opening the door to the discovery of partially-enriched PISN descendants (e.g., \cite{Salvadori_2019,Xing_2023,Koutsouridou_2024}). The PISN contribution to chemical enrichment strongly depends on the upper mass limit of the IMF and on the metallicity range in which very-massive stars form, so that Pop III stars are not necessarily the dominant PISN progenitors \citep[e.g.,][]{Gabrielli_2024a,Simonato_2025,Gabrielli_2026}, an aspect that we will explore in detail in the follow-up work.

As described in Sect.~\ref{sec:methods_synthetic_test}, when fitting the IMF, we fixed the minimum and maximum mass of Pop III CCSN progenitors to $9.6\ \msun$ and $100\ \msun$, respectively, i.e., the mass bounds of the HW12 grid. By doing so, we implicitly assumed that the HW12 models are the truth, and that Pop III stars with ZAMS masses outside of this range do not explode as CCSNe. In reality, many uncertainties exist around the mass limits of CCSN progenitors, both at the low-mass end \citep[e.g.,][]{Ibeling2013,Fraser_2017} and at the high-mass end \citep[e.g.,][]{Heger_2003,Woosley_2017,Sukhbold_2016,Ertl_2016,Smartt_2015,Fraser_2017}. A natural extension would be to treat also the minimum and maximum mass of Pop III CCSN progenitors as free parameters, alongside the IMF slope, as done by \cite{Fraser_2017} (but see the previous section). This could allow to pose independent constraints on these quantities, and explore the degeneracies with the Pop III IMF slope. On the same line, it would be interesting to test different IMF shapes than the power law employed here, including, e.g., double-power-law, log-normal, or Larson IMFs. This would allow us to explore scenarios in which we are trying to fit the real Pop III IMF with a wrong shape, and test whether our machinery would be able to identify such cases. We leave this to the future work.

In the previous section, we showed how implementing the remnant-mass criterion from \cite{Zhang_2008,Jiang_2024,Jiang_2025} affects our results. As already stressed, we intended this as an exploration of how a specific remnant-based recipe, already employed in previous work, can alleviate the model degeneracy, and reduce the bias in the Pop III IMF estimate. However, the physics of massive-star explodability is highly uncertain, and several other recipes exist, including structure-based ones (see, e.g., \citealt{O_Connor_2011,Ugliano_2012, Ertl_2016,Muller_2016,Sukhbold_2016,Ebinger_2020,Burrows2020,Boccioli_2023,Maltsev_2025}; also \citealt{Heger_2023} and references therein). Moreover, the \cite{Zhang_2008,Jiang_2024,Jiang_2025} criterion relies on the assumption of a maximum gravitational mass of a non-rotating NS, that is not universally determined, and that if a SN explodes leaving behind a fallback-BH, then no enrichment takes place. In the follow-up work, we will extend our framework to structure-based explodability recipes, and study their effect on our results.

In this work, we employed the theoretical yields from the HW12 models. Different stellar evolution models can however provide substantially different outcomes. In order to bracket the model uncertainties, it would be relevant to explore how our results change when using different stellar evolution models. For example \cite{Ishigaki_2018}, that we compare our results to in Sect.~\ref{sec:comparison}, adopted the models by \cite{Umeda_2000,Iwamoto_2005,Umeda_2005,Tominaga_2007}. Moreover, \cite{Grimmett_2018} provides models for hypernovae, allowing to include this additional SN class, that in our work can be represented by highly-energetic SNe with $E_{51}=10$. This is out of the scope of this work, and we leave it to the future work.

In order to confidently select second-generation EMP stars, we set a threshold of $[\rm Fe/H]\leq-3.5$ on the EMP sample, following \cite{Koutsouridou_2025}. While lower thresholds would further ensure the exclusion of contaminants from later stellar generations, they would also drastically suppress the sample size. In the future it will be possible to overcome this issue due to the substantial growth of EMP catalogues with new spectroscopic surveys such as \texttt{4MOST}.

Finally, we adopted a forward-modeling approach in order to test the validity of our machinery. Moreover, we applied an unbinned MLE method in order to fit the Pop III IMF. While we showed that this methodology is effective at providing bias-corrected Pop III IMF estimates, a next step would be to convert it to a hierarchical Bayesian framework, as anticipated in the previous section. We leave this to the future work.

\subsection{Implication for Pop III signatures at high redshifts}
The shape of the Pop III IMF inferred from the chemical abundances of EMP stars ($\langle\alpha\rangle\approx 2.3$) stands in apparent conflict with the lower-$\alpha$ IMFs often predicted from simulations of Pop III star formation \citep[for a review, see][]{Klessen23}. If an $\alpha\approx 2.3$ Pop III IMF is assumed to hold universally, then this would have important consequences for the detectability of Pop III signatures at high redshift, $z$, through observations of, for example, individual lensed Pop III stars \citep[e.g.,][]{Zackrisson24}, Pop III star clusters \citep[e.g.,][]{Williams26}, Pop III galaxies \citep[e.g.,][]{Trussler23}, Pop III PISNe \citep[e.g.,][]{Venditti_2024}, and the 21-cm power spectrum/global signal from cosmic dawn \citep[e.g.,][]{Gessey-Jones25}.

\begin{figure}
\centering
\includegraphics[width=\columnwidth]{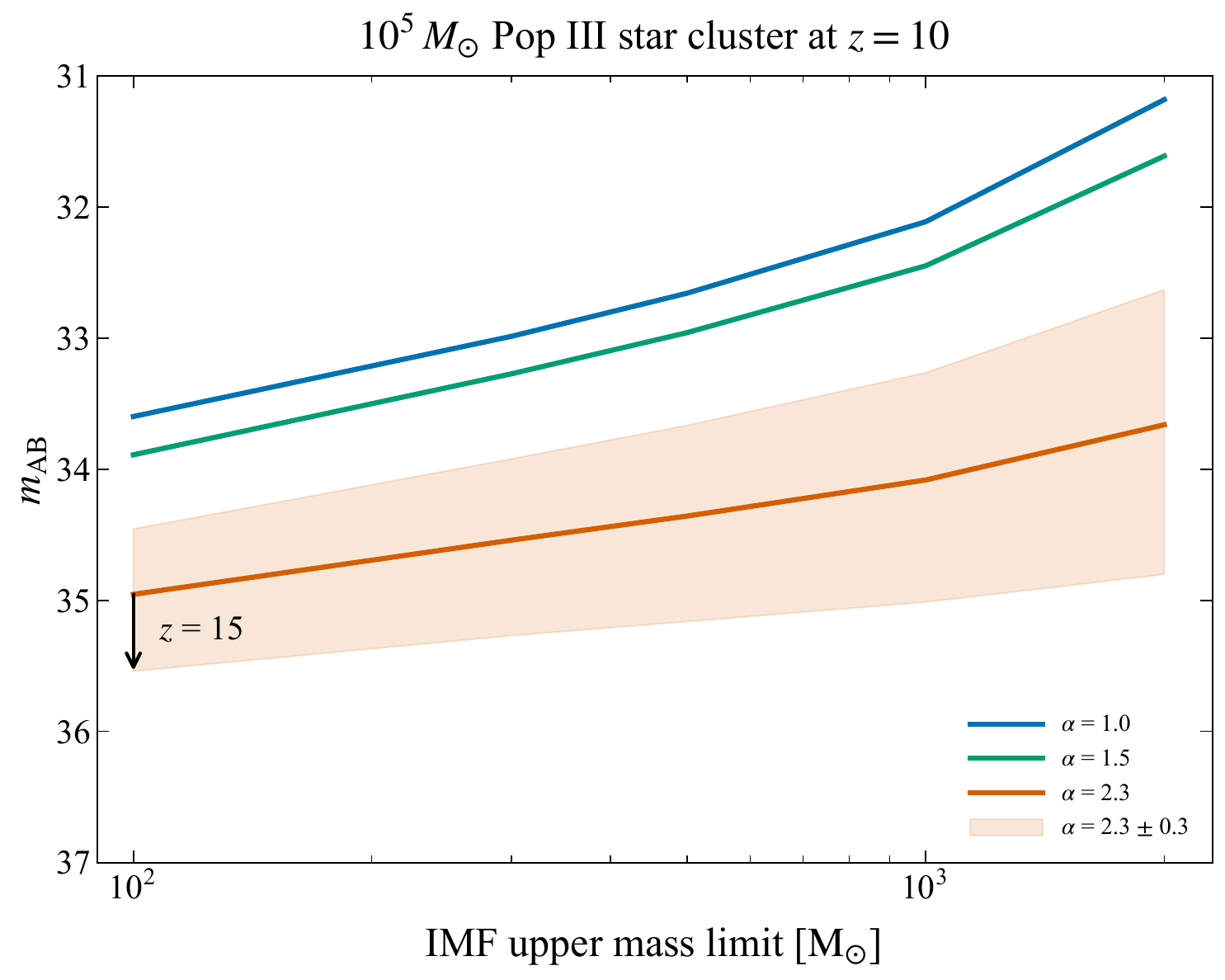}
\caption{Brightness of young (1 Myr), $10^5\ M_\odot$ Pop III star clusters at $z=10$ under various assumptions on the slope $\alpha$ (coloured lines) and upper mass limit of the IMF. Blue and green lines represent top-heavy IMFs ($\alpha=1.0$ and 1.5, respectively), whereas the red line indicates the $\alpha\approx 2.3$ slope favoured in the current paper (with red shading indicating 0.3 uncertainties). The favoured $\alpha=2.3$ model is $\approx 1$--2.5 mag fainter than the top-heavy models, with important consequences for the prospects of detecting Pop III star clusters with \texttt{JWST}. The black arrow, anchored to the \(\alpha = 2.3\) model, indicates the magnitude shift applicable to all models when the star cluster is placed at \(z = 15\) instead of \(z = 10\) (shift of \(\approx + 0.58\) mag)}
\label{fig:high_z_example}
\end{figure}

To illustrate the potential impact of an $\alpha\approx 2.3$ IMF slope on observables in the high-$z$ Universe, we in Figure~\ref{fig:high_z_example} plot the brightness of young (1 Myr) Pop III star clusters of mass $10^5\ M_\odot$ (in line with \citealt{Williams26} predictions at $z\approx 12$) at $z=10$--15, under different assumptions on the IMF, assuming a \cite{Planck_2020} cosmology. For the purpose of this example, we used the \citet{Zackrisson26} spectral energy distributions for Pop III stars derived from \citet{Costa25} stellar evolutionary tracks at 2--2000 $M_\odot$ to model the temporal evolution of the rest-frame 1500 \AA{} stellar continuum flux of single-age star clusters. We extracted the rest-frame 1500 \AA{} flux of every cluster model at age 1 Myr and converted this into an apparent AB magnitude at $z=10$ (observed wavelength 1.65 $\mu$m) and $z=15$  (2.4 $\mu$m). Since our method of inferring the slope of the Pop III IMF from the chemical abundances of EMP stars places no constraints on Pop III stars outside the range of our SN models (progenitor masses 9.6--100 $M_\odot$), we here for simplicity assumed a fixed IMF power-law slope that applies down to a lower mass limit of 0.8 $\msun$ -- set by the lack of detections of Pop III stars surviving to the present epoch for even lower masses \citep[][]{Magg_2019} -- and up to an upper mass limit that we vary in the 100--2000 $\msun$ range.

At $z = 10$--15, the rest-frame 1500 \AA{} integrated stellar continuum of the model star clusters plotted, lies below the detection threshold of the deepest \texttt{JWST} observations to date ($\approx 30$--31 AB mag), but could potentially be rendered detectable by gravitational lensing. At $z=10$, the $\alpha=2.3$ star cluster model is predicted to attain an intrinsic apparent brightness of $\approx 33.5$--35 AB mag (depending on the upper mass limit of the IMF), which would require a gravitational lensing magnification of $\mu\geq$10--50 to bring it above the $\approx 30.8$ AB mag limit of the deepest cluster-lens observations to date \citep{Atek_2025}. The $\alpha=1.0$--1.5 models are $\approx 1$--2 mag brighter, and can therefore be detected with magnifications $\approx 2.5$--6.3 times lower. Since higher magnifications are less likely to be realized (with probability going as $P(>\mu)\propto \mu^{-2}$ in the high-magnification regime) this implies that $\alpha\approx 2.3$ star clusters may require a volume number density $\approx 6$--40 times higher than that of the $\alpha=1$--1.5 star clusters to be rendered detectable in cluster lens fields.

These brightness estimates do not include nebular emission, which may raise the 1500\AA{} continuum flux of a Pop III system by a factor of up to $\approx 6$ \citep{Trussler_2026} for a top-heavy IMF, although the exact boost depends on the escape fraction of ionizing photons through the interstellar medium.

\section{Conclusions}\label{sec:conclusions}

We present a testable methodology to constrain the Pop III IMF from EMP stars. We considered the most up-to-date catalogue of EMP abundances from the SAGA database, corrected for 3D and non-LTE effects by \citet{Koutsouridou_2025}, and we matched them to theoretical yields from the \citet{Heger_2010} (with an update from 2012; HW12) stellar evolution models to infer the properties of the exploding Pop III progenitors. Following a Monte Carlo approach, we thus obtained distributions of Pop III progenitor masses, that we fitted with a power law in order to estimate the Pop III IMF slope, $\alpha$. Furthermore, we developed a detailed, forward-modeling synthetic test by self-consistently creating a mock sample of EMP abundances, and subjecting it to our machinery. This allowed us to quantify the bias on the $\alpha$ estimate, $\Delta\alpha$, introduced by the methodology, and finally infer bias-corrected constraints on the Pop III IMF slope.

Our methodology is able to retrieve the correct Pop III IMF slope for $\alpha$ around 1.5, while it overestimates(underestimates) the slope for lower(higher) values, albeit by $\Delta\alpha\lesssim 1$ for most $\alpha$ values. For a Salpeter-like slope of 2.35, we found $|\Delta\alpha|=+0.32$, while the bias can increase up to $\Delta\alpha=+1.35$ for $\alpha=-1$, $\Delta\alpha=+0.71$ for $\alpha=0$, and $|\Delta\alpha|=+0.65$ for $\alpha=3$. We found that the main driver of the bias is the degeneracy in the theoretical yields from the stellar evolution models, while the discreteness of the HW12 model grid does not significantly affect the $\alpha$ estimate. 

Adopting a minimum-dilution condition and a remnant-mass criterion alleviates the model degeneracy and reduces the bias, yielding $|\Delta\alpha|=0.10$ for a Salpeter-like slope, $\Delta\alpha=+1.07$ for $\alpha=-1$, $\Delta\alpha=+0.62$ for $\alpha=0$, and $|\Delta\alpha|=+0.38$ for $\alpha=3$. 

Applying the methodology to the real EMP sample, and correcting for the quantified bias, we were finally able to constrain the Pop III IMF slope to $\alpha=2.26^{+0.31}_{-0.30}$, for our fiducial case with minimum-dilution condition only. Interestingly, this estimate is compatible with the canonical Salpeter-like IMF of Pop II/I stars. Our results thus indicate that the IMF of the first stars might have not been dissimilar from that of stellar populations in our local Universe, possibly hinting at a universality of the star formation process. 

A Salpeter-like Pop III IMF would have important consequences for our understanding of the high-redshift Universe and the detectability of Pop III signatures with \texttt{JWST}, as we illustrated by predicting the brightness of Pop III star clusters under different assumptions on the IMF. Our favoured IMF slope yields substantially fainter star clusters at $z=10$--15 compared to those with more top-heavy IMFs proposed by the literature, requiring higher gravitational lensing magnifications and thereby reducing their prospects for detection.

The framework presented in this work invites for several applications. In a follow-up work, we will employ it to forecast the impact on the Pop III constraints of surveys such as \texttt{4MOST} and \texttt{WEAVE}, that are expected to significantly boost the sample of EMP stars.

\section*{Acknowledgements}

The authors warmly thank K.\ Lind, T.\ T.\ Hansen, C.\ J.\ Hansen, V.\ Placco, I.\ U.\ Roederer, N.\ Christlieb, R.\ Schoenrich, A.\ Aggarwal, F.\ R.\ N.\ Schneider, Y.\ Götberg, and S.\ Woosley for the useful comments and discussions.  
FG, TN and EZ acknowledge financial support from the Carl Trygger Foundation for scientific research (grant CTS 24: 3297). EZ acknowledges project grant 2022-03804 from the Swedish Research Council (Vetenskapsr\aa{}det).
This work was supported by computational resources provided by the Australian Government through the National Computational Infrastructure (NCI) under the National Computational Merit Allocation Scheme (project y89).
We acknowledge the use of Claude (Sonnet v5.5) for code testing and language editing.

\section*{Data Availability}

The data used in this work will be made available upon request.



\bibliographystyle{mnras}
\bibliography{popiii_des}




\appendix

\onecolumn

\section{Progenitor mass, explosion energy, and mixing fraction grids}\label{sec:appendix_MEX_grids}

In this section, we describe in more detail the ZAMS mass--explosion energy--mixing fraction grid that we employ to generate our mock EMP sample.

As described in Sect.~\ref{sec:methods_grid}, we built this grid by applying our Monte Carlo procedure to the real sample of EMP stars, including abundance perturbation and matching to the HW12 yields with \texttt{STARFIT}. This forward-modeling approach allowed us to generate a mock EMP sample in a fully self-consistent way, by predicting which progenitor-property distributions our methodology found within the real EMP sample, and exploiting such distributions to assign realistic Pop III-progenitor properties to our mock EMP sample.

\begin{figure}
\centering
\includegraphics[width=\columnwidth]{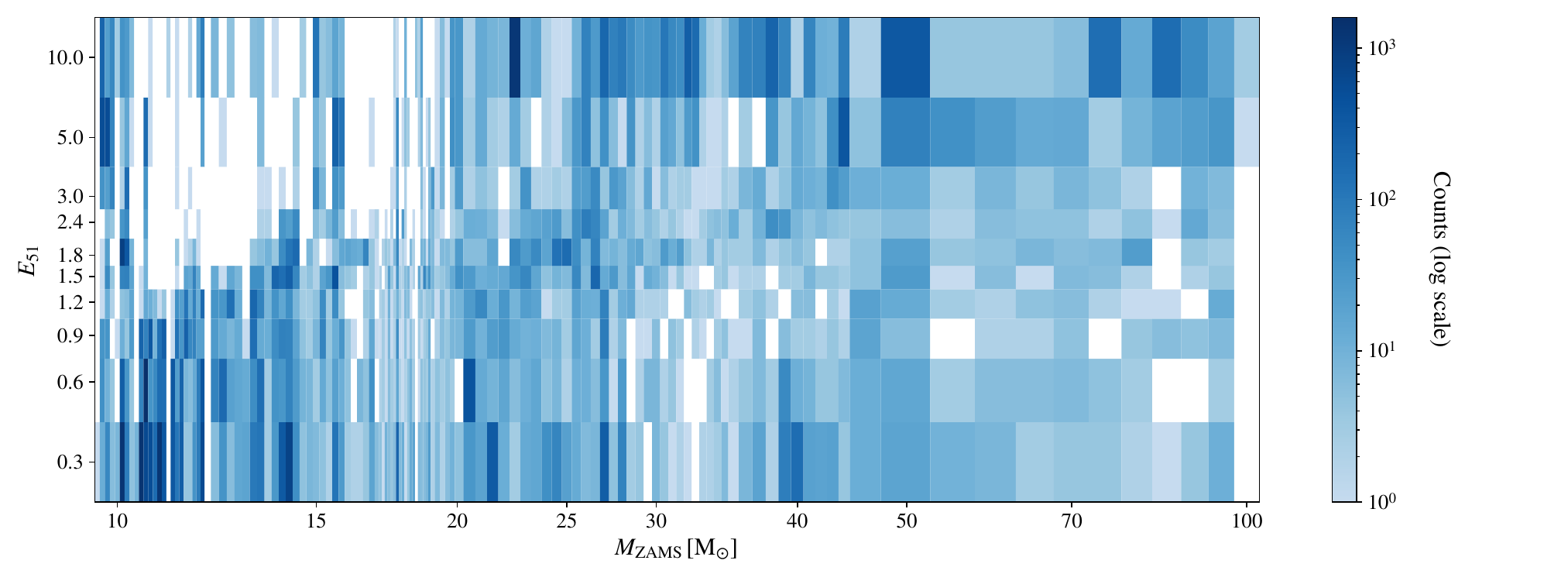}
\caption{Explosion energy, $E_{51}$, distribution as a function of progenitor mass, $M_{\rm ZAMS}$, for all $\chi_{\nu}^2<3$ \texttt{STARFIT} solutions on the selected \citet{Koutsouridou_2025} EMP sample. Bins correspond to the grid of HW12, whose yields we used.}
\label{fig:grid_ME}
\end{figure}

\begin{figure}
\centering
\includegraphics[width=\columnwidth]{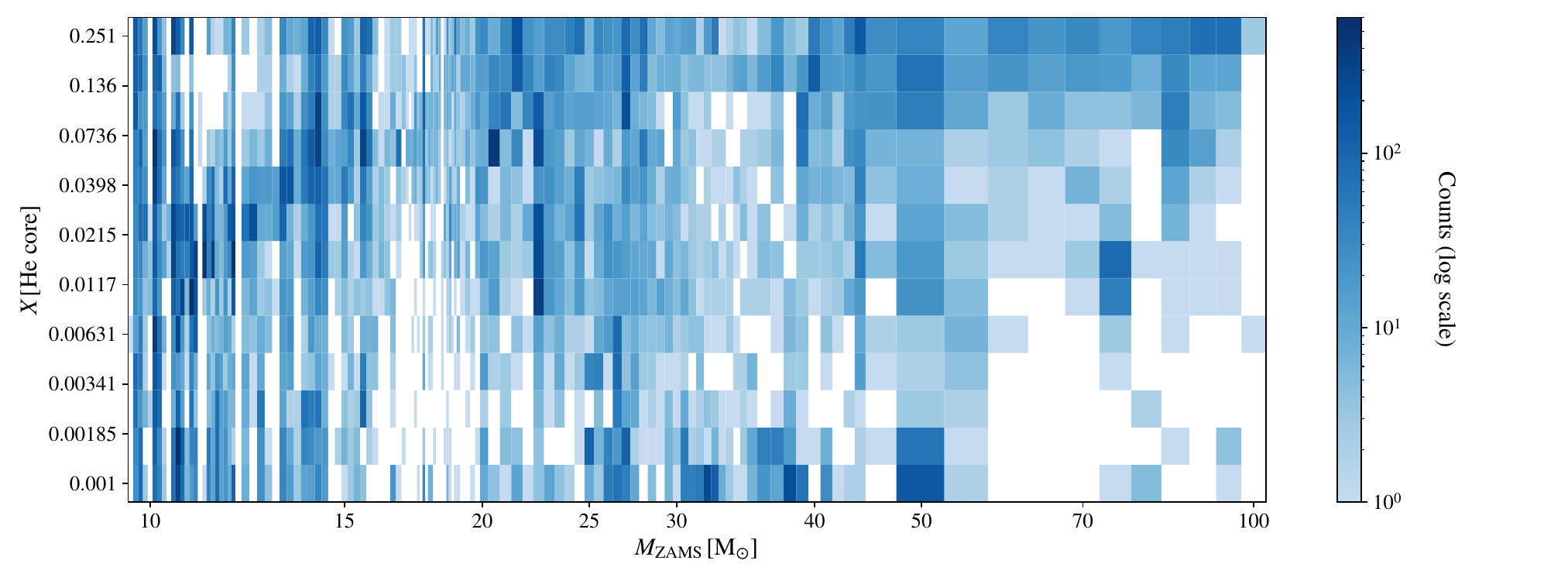}
\caption{As Fig.~\ref{fig:grid_ME}, for the mixing fraction $X$.}
\label{fig:grid_MX}
\end{figure}

\begin{figure}
\centering
\includegraphics[width=\columnwidth]{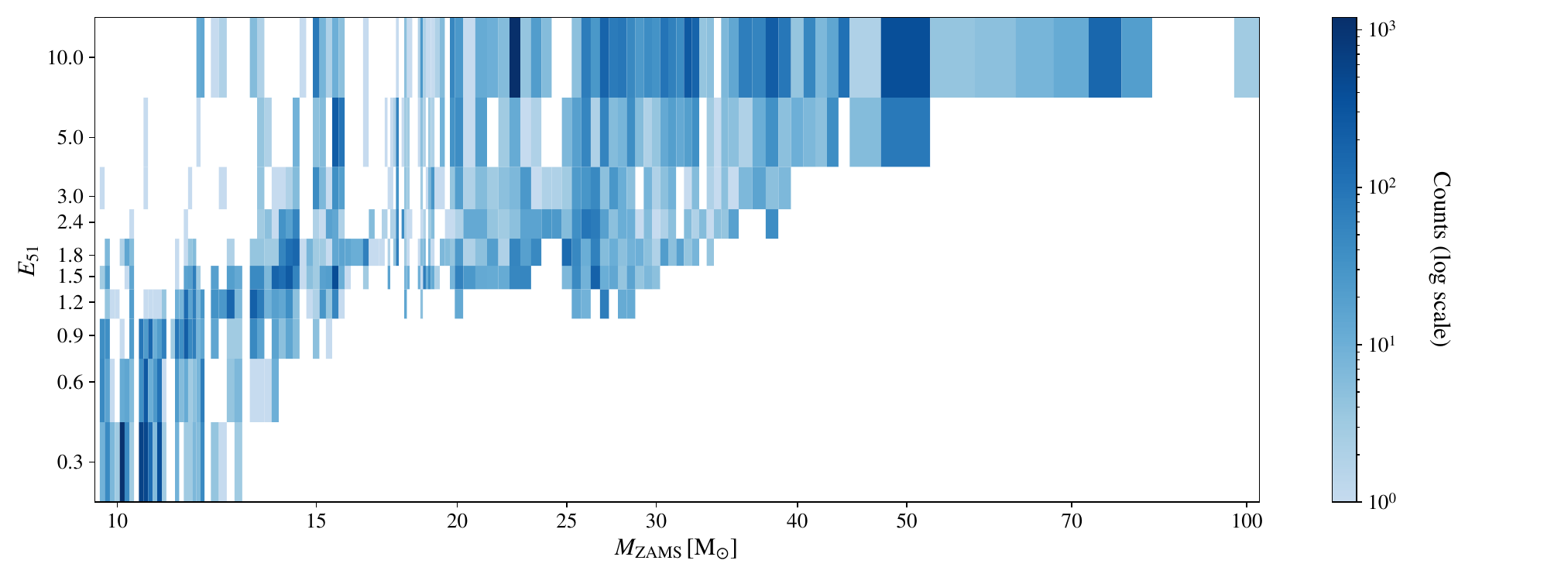}
\caption{As Fig.~\ref{fig:grid_ME}, for the case with minimum-dilution and remnant-mass conditions.}
\label{fig:grid_ME_dilexpl}
\end{figure}

Figures \ref{fig:grid_ME} and \ref{fig:grid_MX} show our obtained $M_{\rm ZAMS}-E_{\rm 51}$ and $M_{\rm ZAMS}-X$ distributions, respectively. The colorbar indicates the number of best-fit ($\chi_{\nu}^2<3$) \texttt{STARFIT} solutions in each property bin, accounting for the whole real EMP sample and for the 1000 abundance perturbations. These distributions thus express the relation between Pop III progenitors ZAMS mass, explosion energy and mixing fraction, accounting for the EMP abundance measurement uncertainties, and under the assumption that the HW12 models represent the true Pop III physics. We partially suspended this assumption in Sect.~\ref{sec:results_minimum_dilution}, Sect.~\ref{sec:discussion_explodability}, and Appendix \ref{sec:appendix_explodability}, where we removed non-physical solutions by imposing additional condition on minimum dilution in the ISM and remnant mass, as shown in Fig.~\ref{fig:grid_ME_dilexpl}.

A correlation is expected between the ZAMS mass and explosion energy of massive Pop III stars when trying to explain an observed abundance pattern (e.g., \cite{Umeda_2005,Heger_2010,Nordlander_2017,Jiang_2024,Jiang_2025}), that is at least partially responsible for the model degeneracy discussed throughout this work. While for individual EMP stars a clear $M_{\rm ZAMS}-E_{\rm 51}$ correlation can be identified (see, e.g., Fig.~10 in \cite{Nordlander_2017}), the task becomes harder when considering a whole sample of perturbed EMP abundances, also due to the strong model degeneracies themselves. While this explains the crowdedness of Fig.~\ref{fig:grid_ME}, the expected $M_{\rm ZAMS}-E_{\rm 51}$ correlation can be seen, with $E_{51}$ increasing with increasing $M_{\rm ZAMS}$, for example in the $\sim[10, 15]\, \msun$ or $M_{\rm ZAMS}\gtrsim 20\, \msun$ ranges. The correlation appears much clearer in Fig.~\ref{fig:grid_ME_dilexpl}, after applying both minimum-dilution and remnant-mass conditions.

\section{Mock abundances}\label{sec:appendix_mock_abundances}

\begin{figure}
\centering
\begin{subfigure}[b]{0.5\textwidth}
    \centering
    \includegraphics[width=\textwidth]{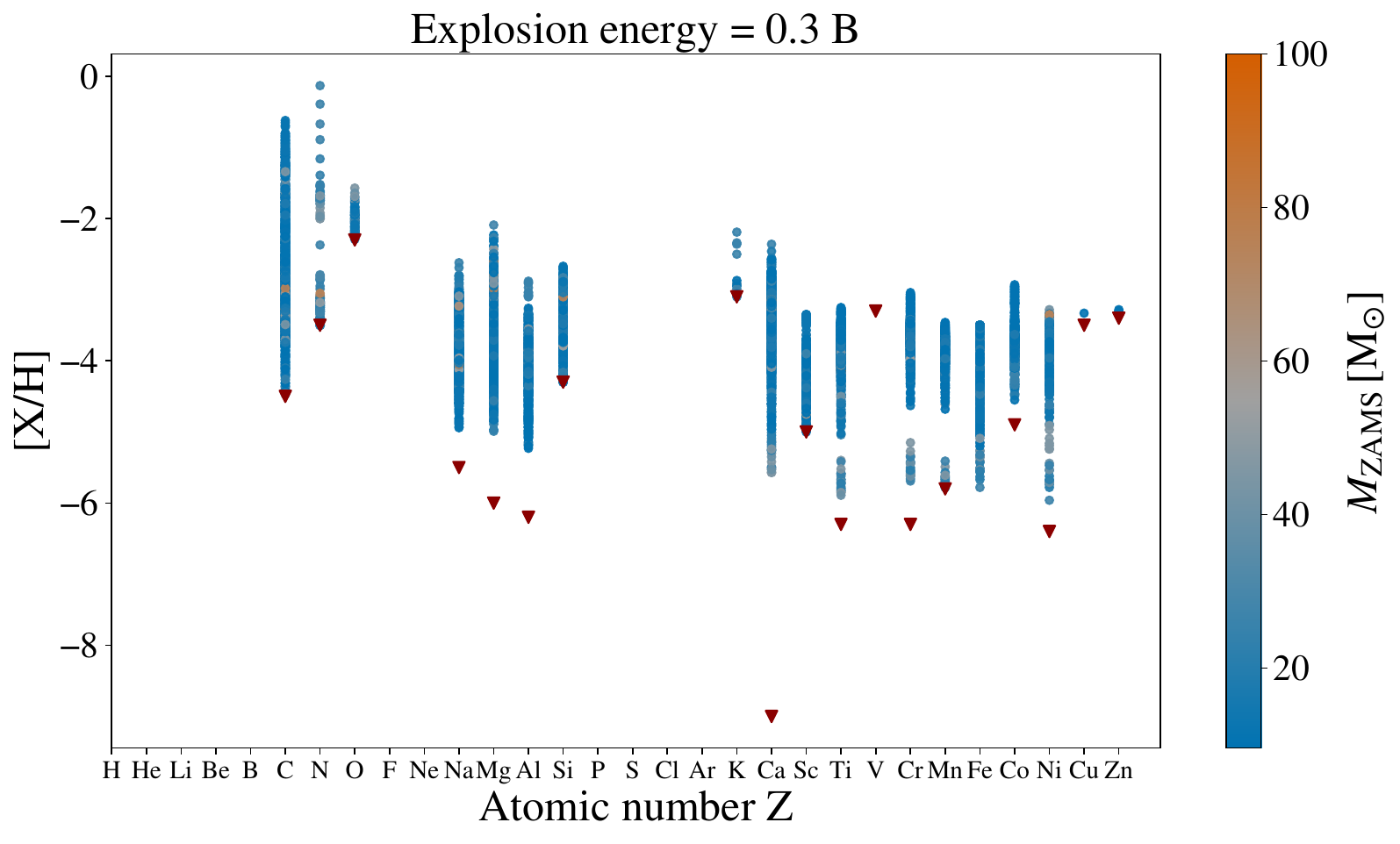}
\end{subfigure}%
\begin{subfigure}[b]{0.5\textwidth}
    \centering
    \includegraphics[width=\textwidth]{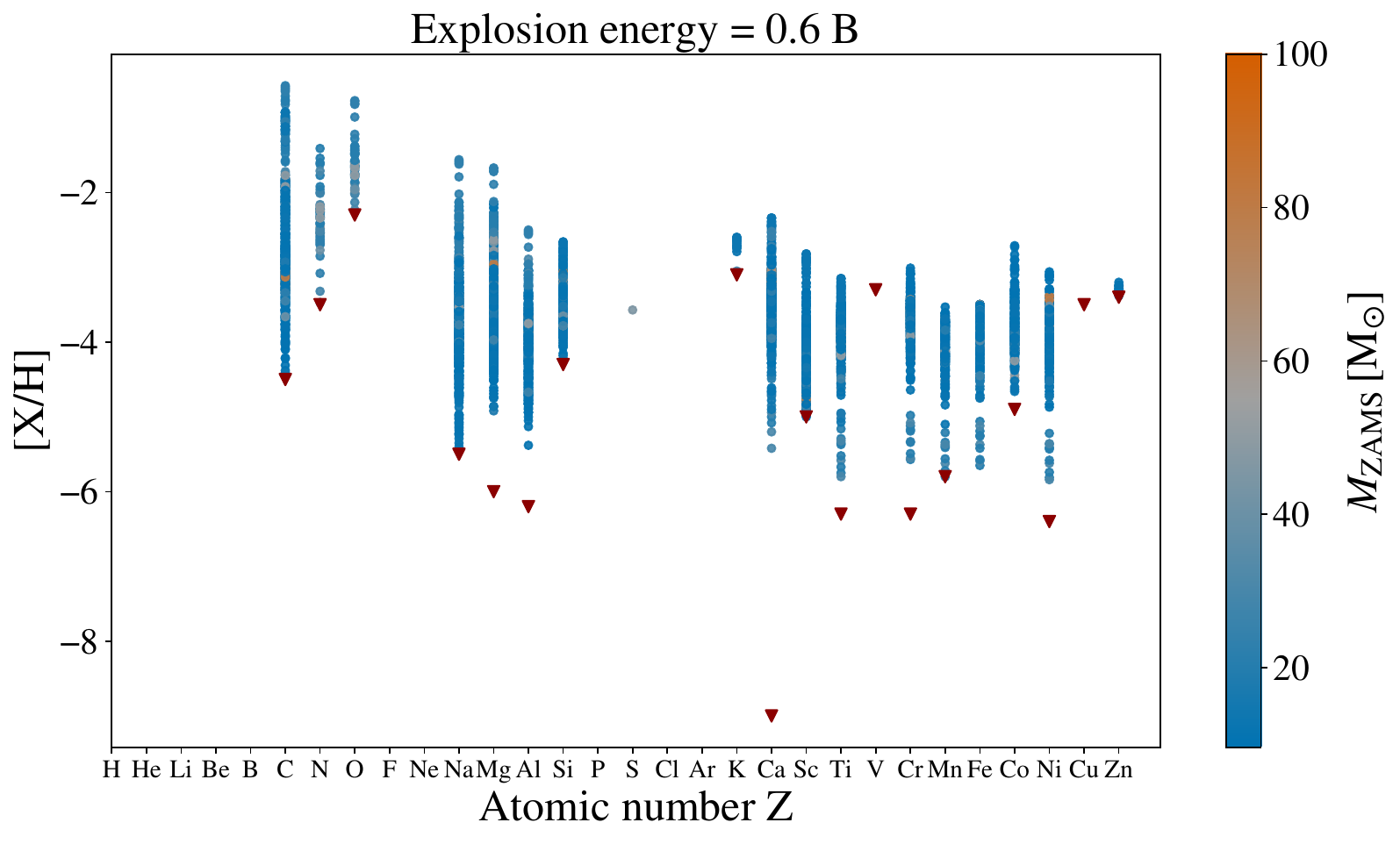}
\end{subfigure}\\
\begin{subfigure}[b]{0.5\textwidth}
    \centering
    \includegraphics[width=\textwidth]{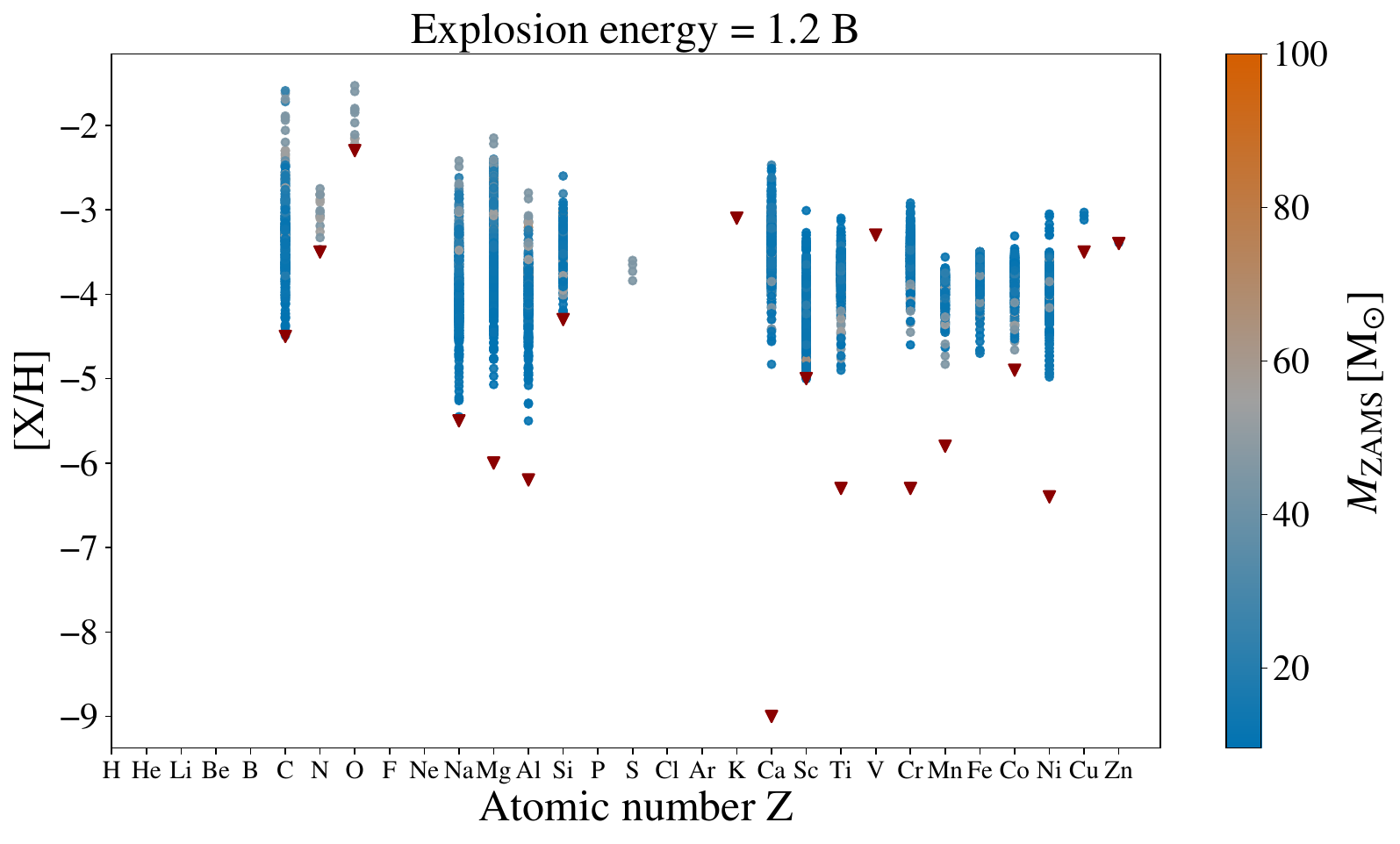}
\end{subfigure}%
\begin{subfigure}[b]{0.5\textwidth}
    \centering
    \includegraphics[width=\textwidth]{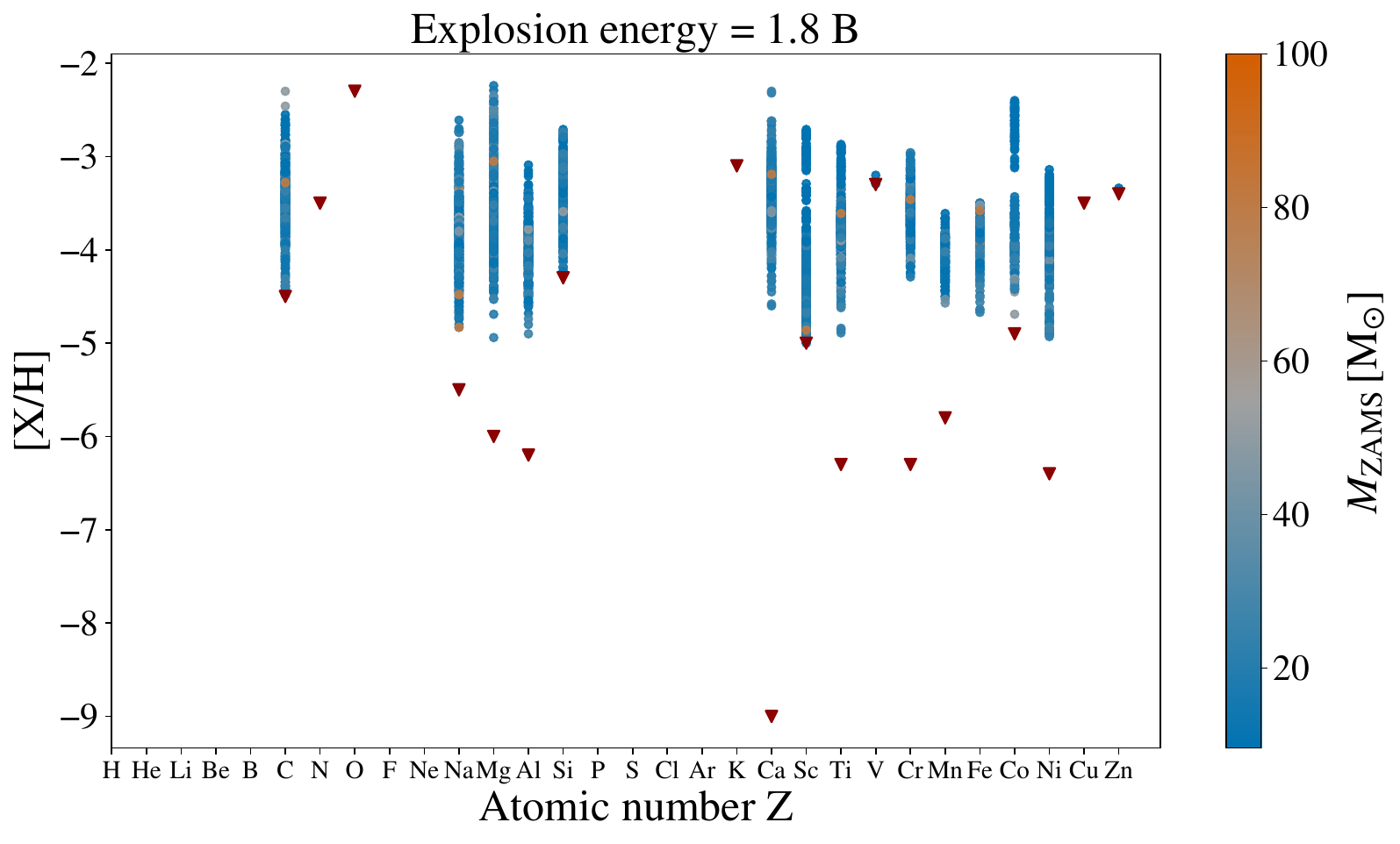}
\end{subfigure}\\
\begin{subfigure}[b]{0.5\textwidth}
    \centering
    \includegraphics[width=\textwidth]{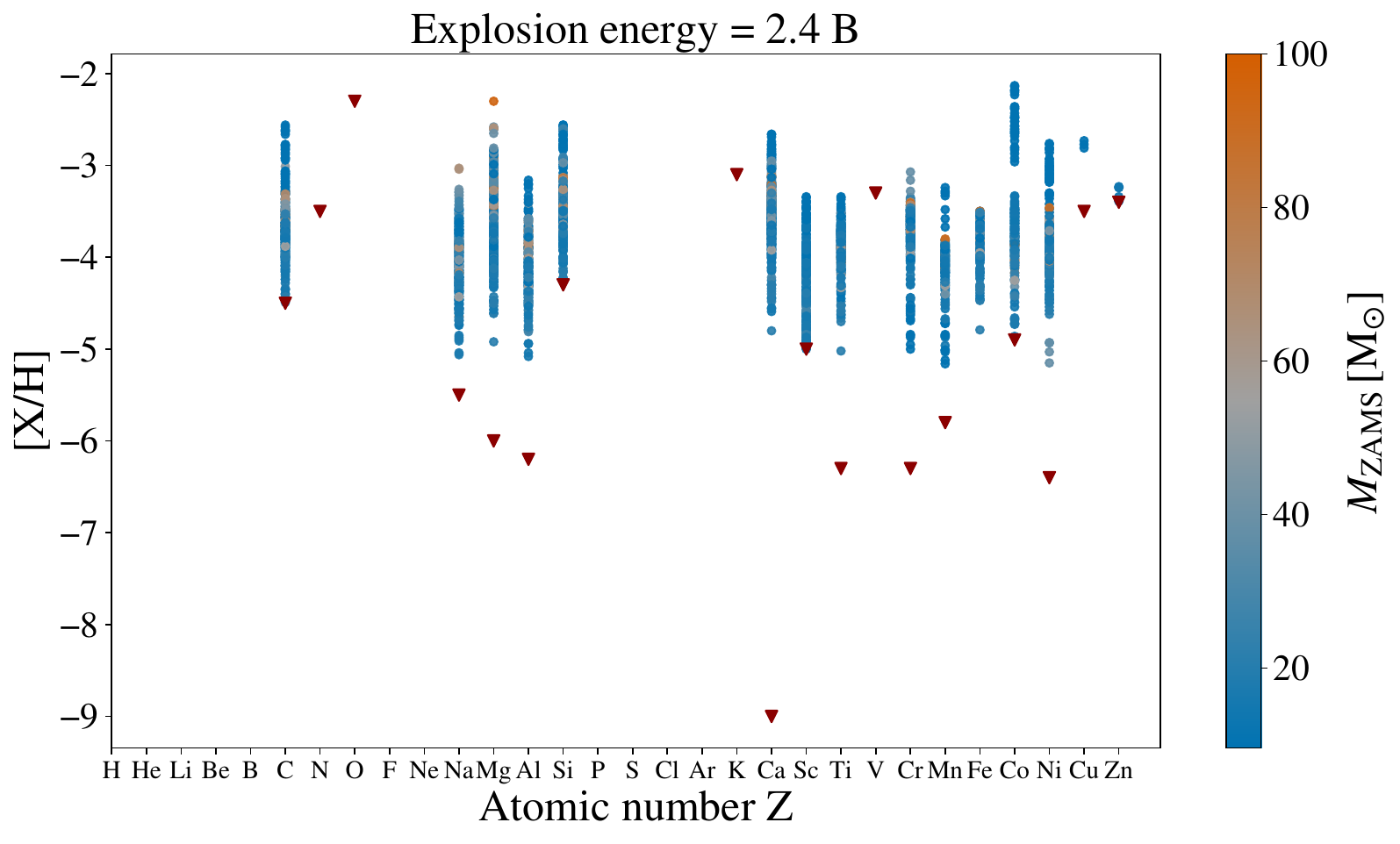}
\end{subfigure}%
\begin{subfigure}[b]{0.5\textwidth}
    \centering
    \includegraphics[width=\textwidth]{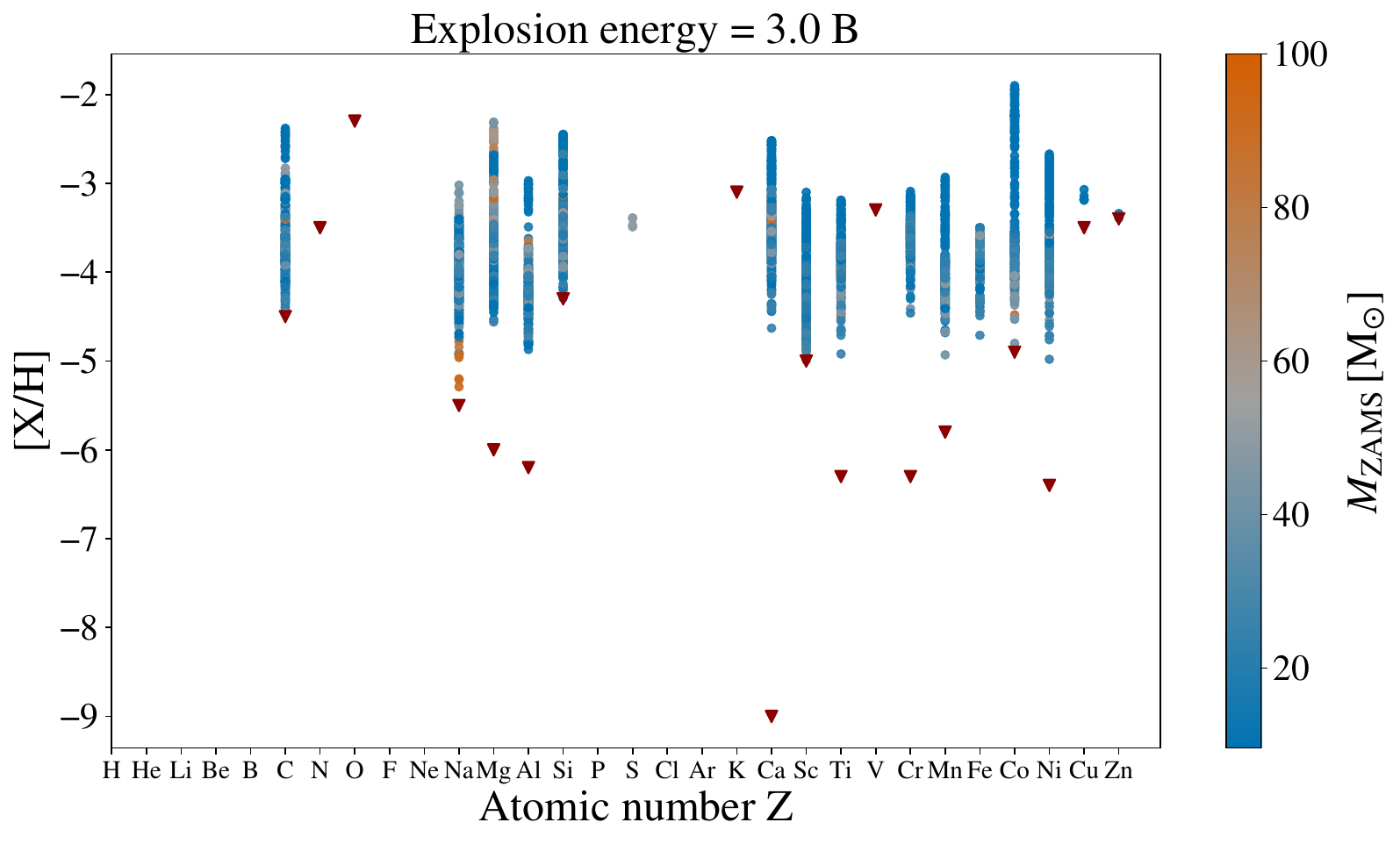}
\end{subfigure}\\
\begin{subfigure}[b]{0.5\textwidth}
    \centering
    \includegraphics[width=\textwidth]{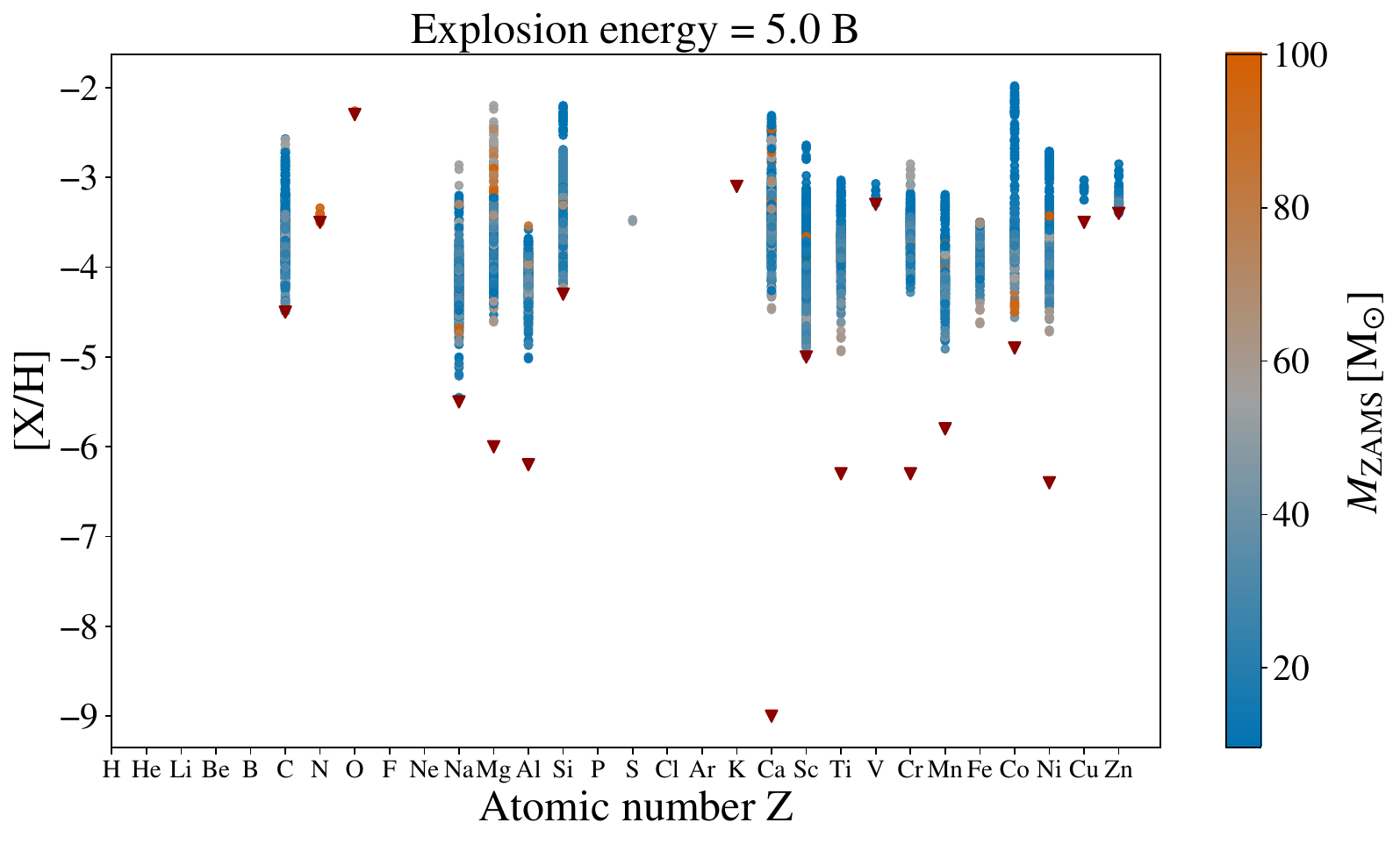}
\end{subfigure}%
\begin{subfigure}[b]{0.5\textwidth}
    \centering
    \includegraphics[width=\textwidth]{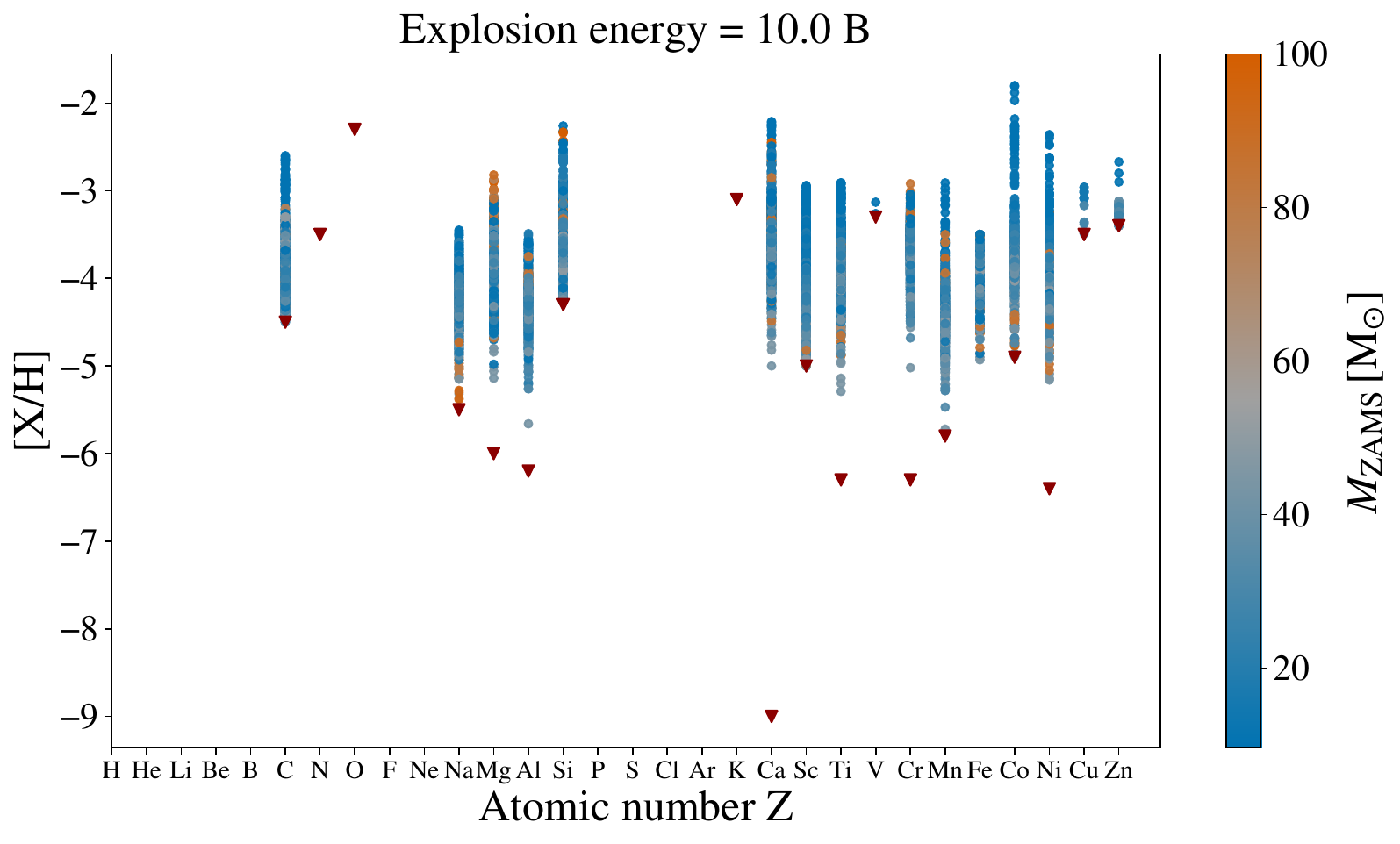}
\end{subfigure}
\caption{$\rm [X/H]$ abundances of the whole mock EMP population, for the no-dilution synthetic test with $\alpha_{\rm true}=2.35$. The colorbar shows the ZAMS mass of the corresponding HW12 models, while each panel shows a different fixed explosion energy. All mixing fractions are included. Upper limits are shown with red arrows.}
\label{fig:mock_abundances}
\end{figure}

Fig.~\ref{fig:mock_abundances} shows the mock EMP [X/H] abundances as a function of the atomic number $Z$, that we generated for our no-dilution synthetic test with $\alpha_{\rm true}=2.35$ as described in Sect.~\ref{sec:methods_synthetic_test}: we randomly extracted Pop III progenitor masses from a ``true'' IMF, assigned them explosion energies and mixing fractions based on the $M_{\rm ZAMS}-E_{51}-X$ grid, and recovered the corresponding yields from the HW12 models. We show the whole samples for all Pop III progenitor $M_{\rm ZAMS}$ values, shown in the colorbar, and for different fixed explosion energies, from $E_{51}=0.3$ to $10$, in different panels. Red triangles indicate our simulated measurement upper limits, that we impose mostly based on \cite{Keller_2014,Nordlander_2019} (see Sect.~\ref{sec:methods_synthetic_test} for more details).

As one can see, most points are in blue, corresponding to the lower mass range, due to the IMF sampling. The number of red points, corresponding to higher masses, increases with increasing $E_{51}$, due to the $M_{\rm ZAMS}-E_{51}$ correlation described in \ref{sec:appendix_MEX_grids}.

\section{Test of HW12 model discreteness}\label{sec:appendix_model_discreteness}

As explained in Sect.~\ref{sec:results_meth_test}, we performed a separate synthetic test in order to assess the effect of the discreteness and varying resolution of the HW12 parameter grid on the Pop III IMF estimate. In this section, we describe this test in more detail.

\begin{figure}
\centering
\includegraphics[width=0.5\textwidth]{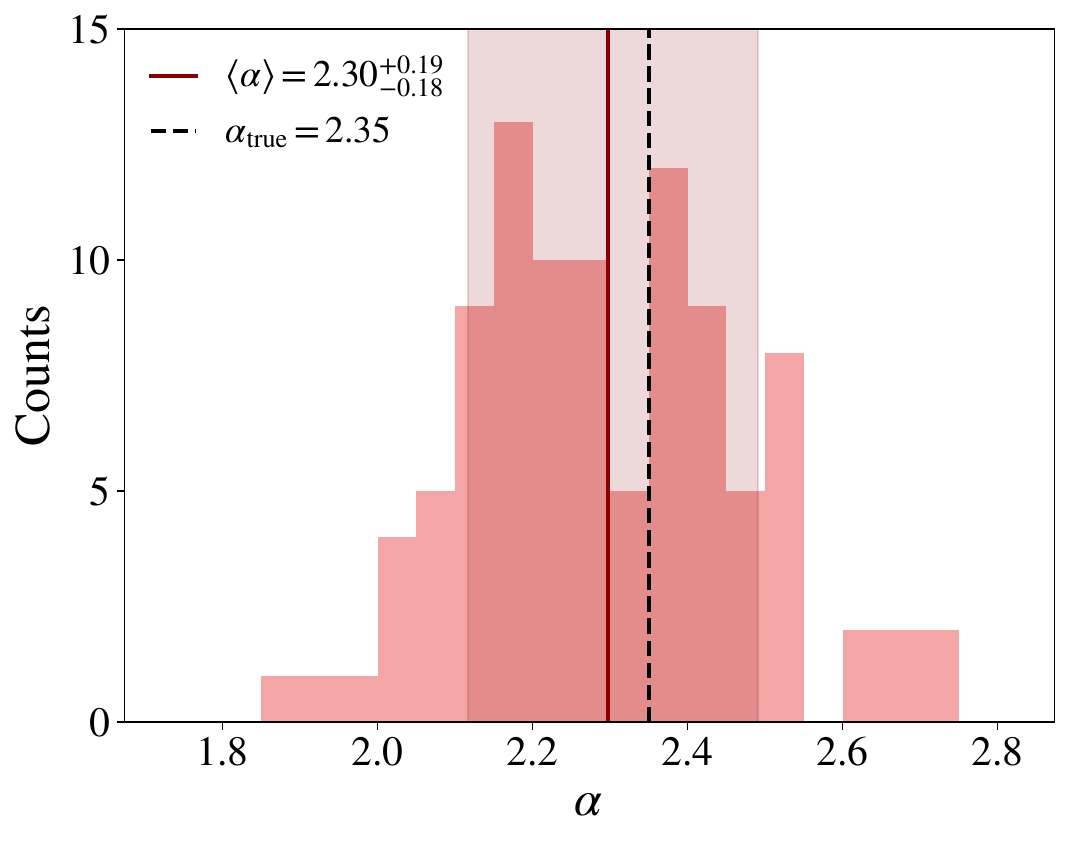}
\caption{Distribution of recovered IMF slopes after the model-discreteness test for $\alpha_{\rm true}=2.35$ (dashed-black line), with median and 16-th/84-th percentiles (red line and band).}
\label{fig:model_discreteness}
\end{figure}

Analogously to our main, model-degeneracy synthetic test (Sect.~\ref{sec:methods_synthetic_test}), we defined a ``true'', power-law shaped Pop III IMF with $\alpha_{\rm true}=2.35$, from which we randomly drew 100 masses. We then found the nearest values in the HW12 $M_{\rm ZAMS}$ grid, and fitted the resulting $M_{\rm ZAMS}$ distribution with our unbinned MLE method (Sect.~\ref{sec:methods_synthetic_test}). We repeated this procedure for 100 random realizations, thus obtaining the distribution of inferred $\alpha$ values shown in Fig.~\ref{fig:model_discreteness}. We took the median and 16-th/84-th percentiles of this distribution as our $\langle\alpha\rangle$ estimate, as shown by the red line and band.

We got $\langle\alpha\rangle=2.30\pm 0.18$, highly consistent with the true value of 2.35. We thus found that model discreteness does not in itself produce a bias in the Pop III IMF slope estimate.

\section{Pop III IMF slope likelihood}\label{sec:appendix_likelihood}

\begin{figure}
\centering
\includegraphics[width=0.6\textwidth]{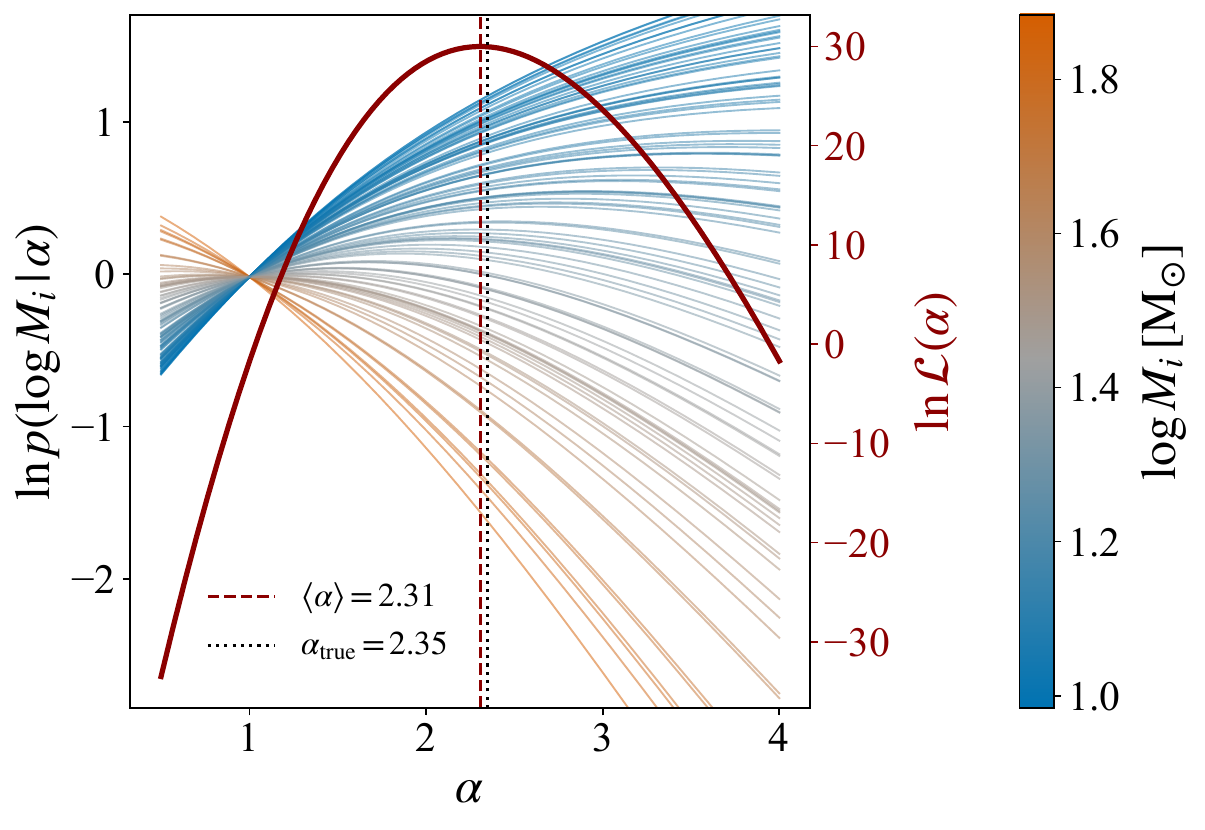}
\caption{Individual log-likelihoods, $\ln p(\log M_i|\alpha)$, as a function of $\alpha$, for a random sample of 100 ZAMS mass between 9.6 and 100 $\msun$, ${\log M_i}$ (indicated by the colorbar). The total log-likelihood, $\ln \mathcal{L}(\alpha)$, is shown in red (see Eq.~\ref{eq:likelihood}). The true and estimated $\alpha$ values for this explanatory case are also shown (dotted-black and dashed-red lines, respectively; see the text).}
\label{fig:likelihood}
\end{figure}

This section is meant as a complement to Sect.~\ref{sec:methods_synthetic_test}, that allows to better appreciate our IMF fitting method and likelihood choice. Fig.~\ref{fig:likelihood} shows the individual and total likelihoods as a function of Pop III IMF slope, that we computed for an explanatory case in which we directly fitted a sample of 100 masses randomly drawn from a fixed IMF with $\alpha=2.35$. The colorbar indicates the range of masses sampled from the IMF, in logarithmic form. The individual likelihoods associated to each mass -- equivalent to the IMF itself -- $p(\log M_i|\alpha)\equiv\phi(\log M_i,\alpha)$, are plotted with corresponding colors. We show the total likelihood, given by the sum of the individual ones, in red. All likelihoods are plotted in logarithmic form. As one can see, summing the individual likelihoods allows to obtain a regular and well-defined total likelihood, with a clear maximum at $\alpha=2.31$.

\section{Best-fit mass distributions}\label{sec:appendix_mass_histograms}

\begin{figure}
\centering
\begin{subfigure}[b]{0.32\textwidth}
    \centering
    \includegraphics[width=\textwidth]{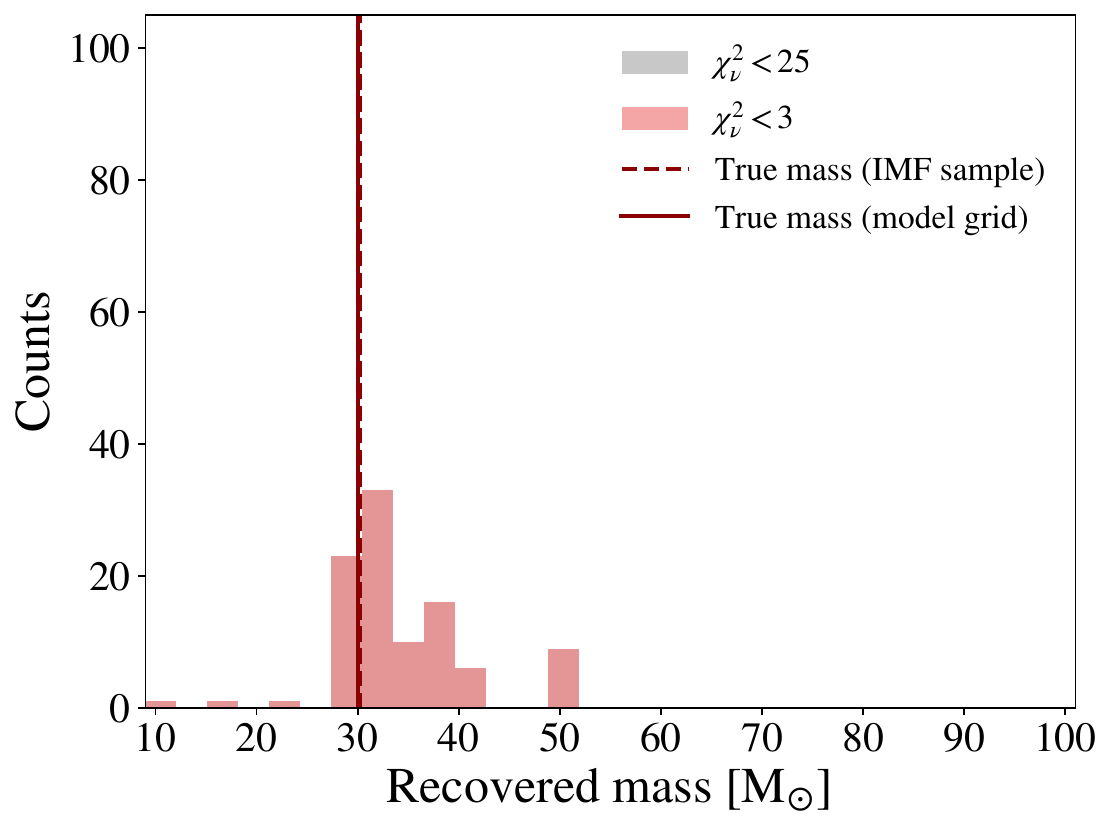}
\end{subfigure}%
\begin{subfigure}[b]{0.32\textwidth}
    \centering
    \includegraphics[width=\textwidth]{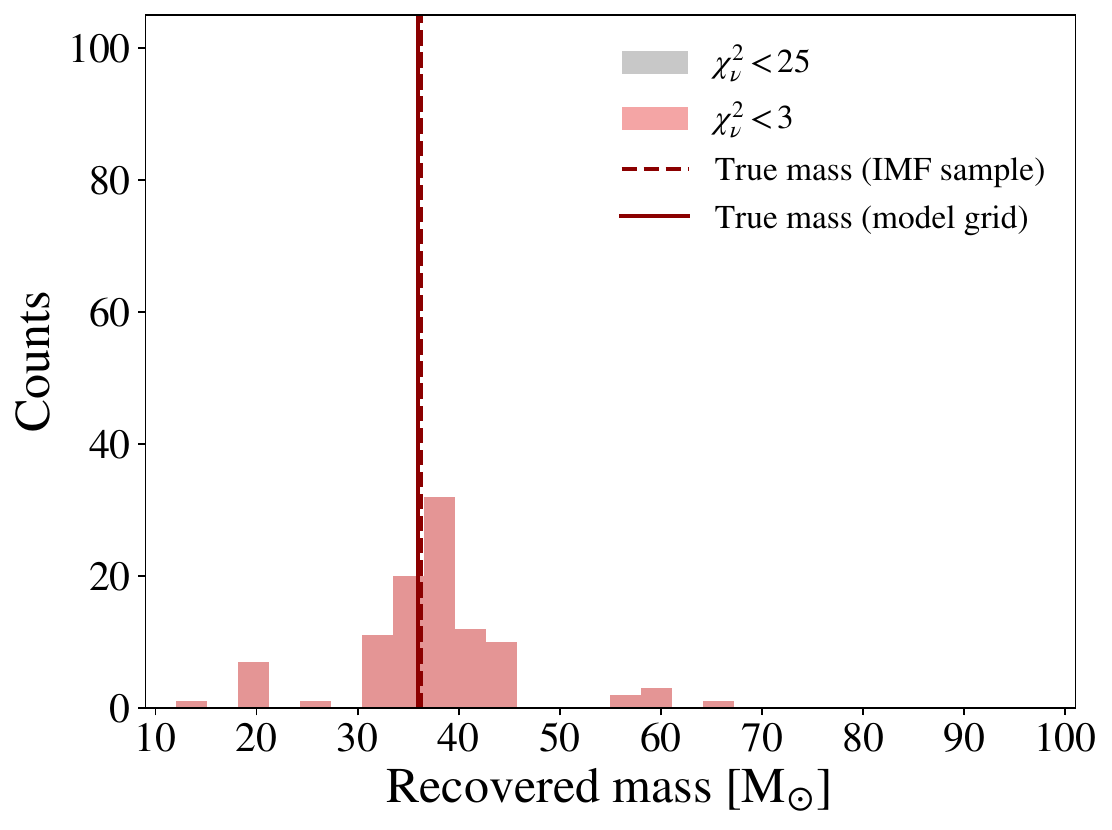}
\end{subfigure}%
\begin{subfigure}[b]{0.32\textwidth}
    \centering
    \includegraphics[width=\textwidth]{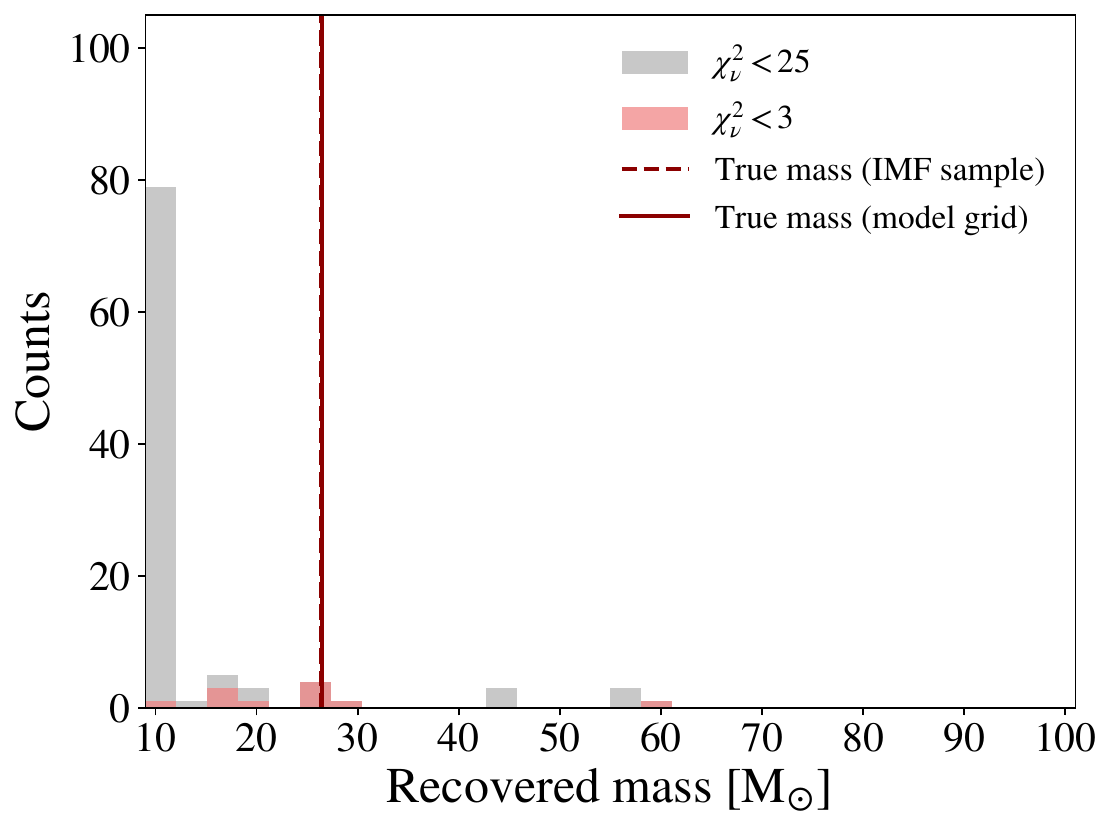}
\end{subfigure}\\
\begin{subfigure}[b]{0.32\textwidth}
    \centering
    \includegraphics[width=\textwidth]{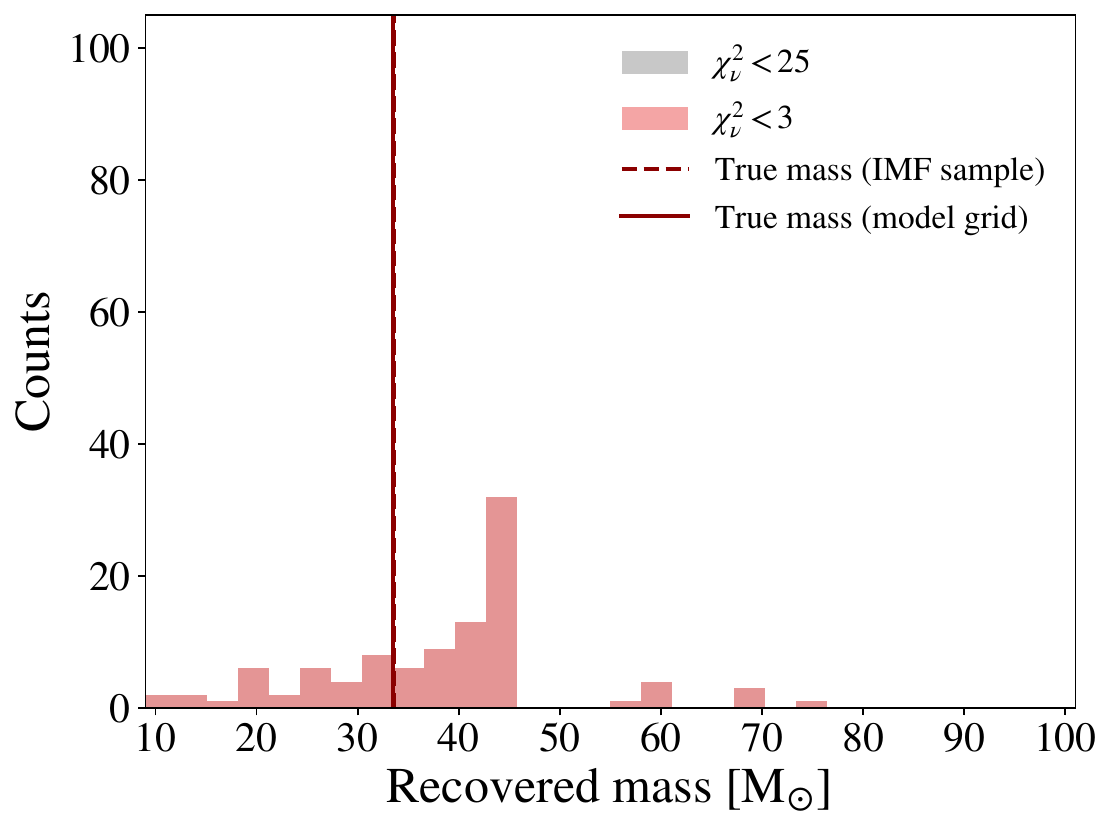}
\end{subfigure}%
\begin{subfigure}[b]{0.32\textwidth}
    \centering
    \includegraphics[width=\textwidth]{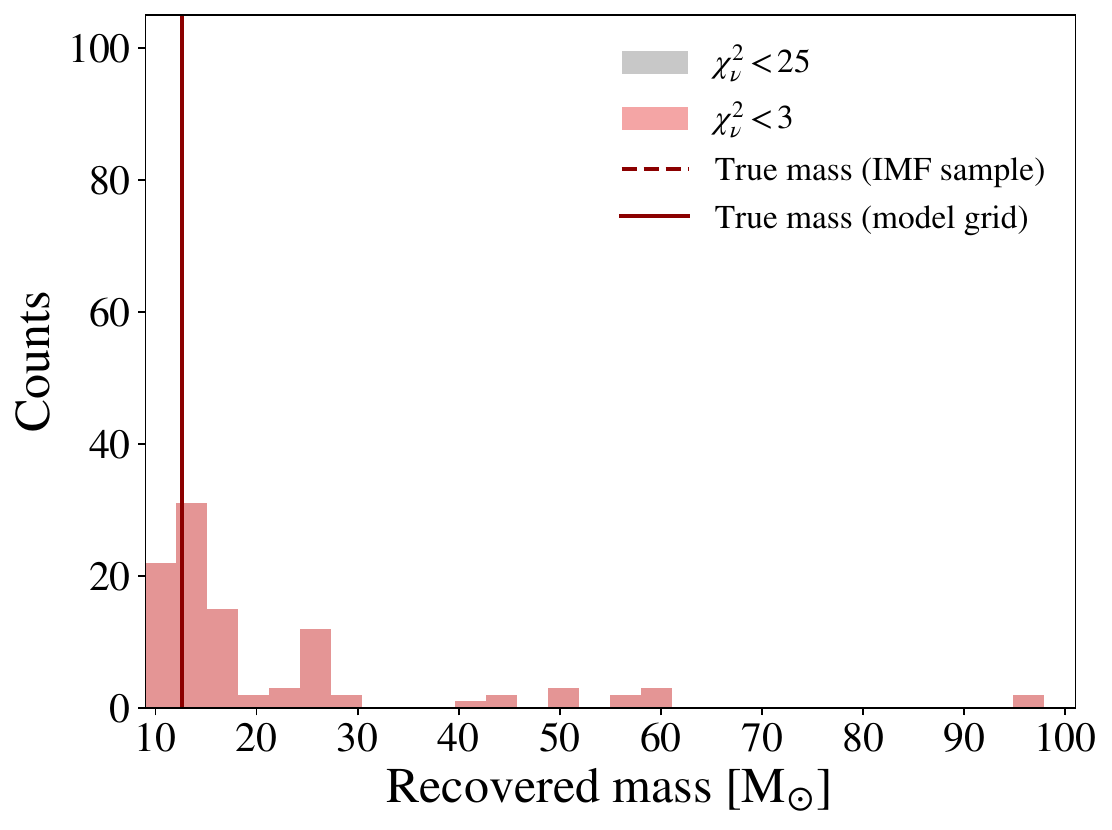}
\end{subfigure}%
\begin{subfigure}[b]{0.32\textwidth}
    \centering
    \includegraphics[width=\textwidth]{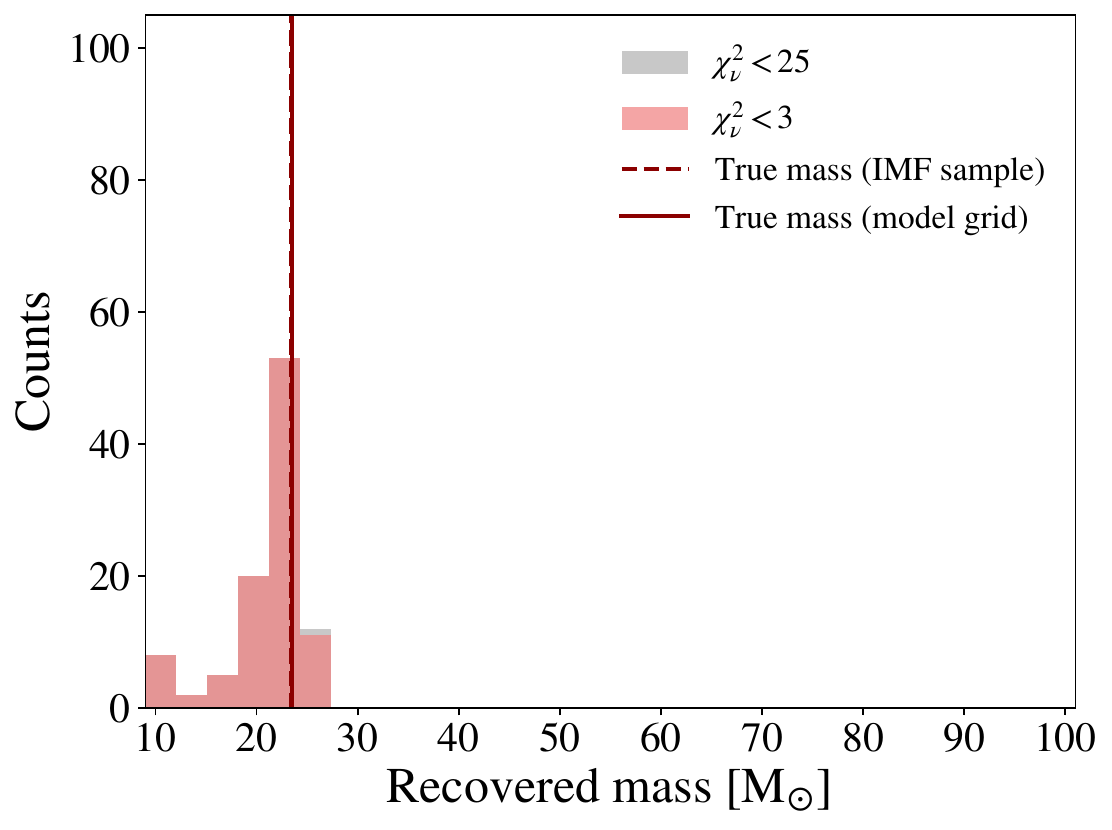}
\end{subfigure}\\
\begin{subfigure}[b]{0.32\textwidth}
    \centering
    \includegraphics[width=\textwidth]{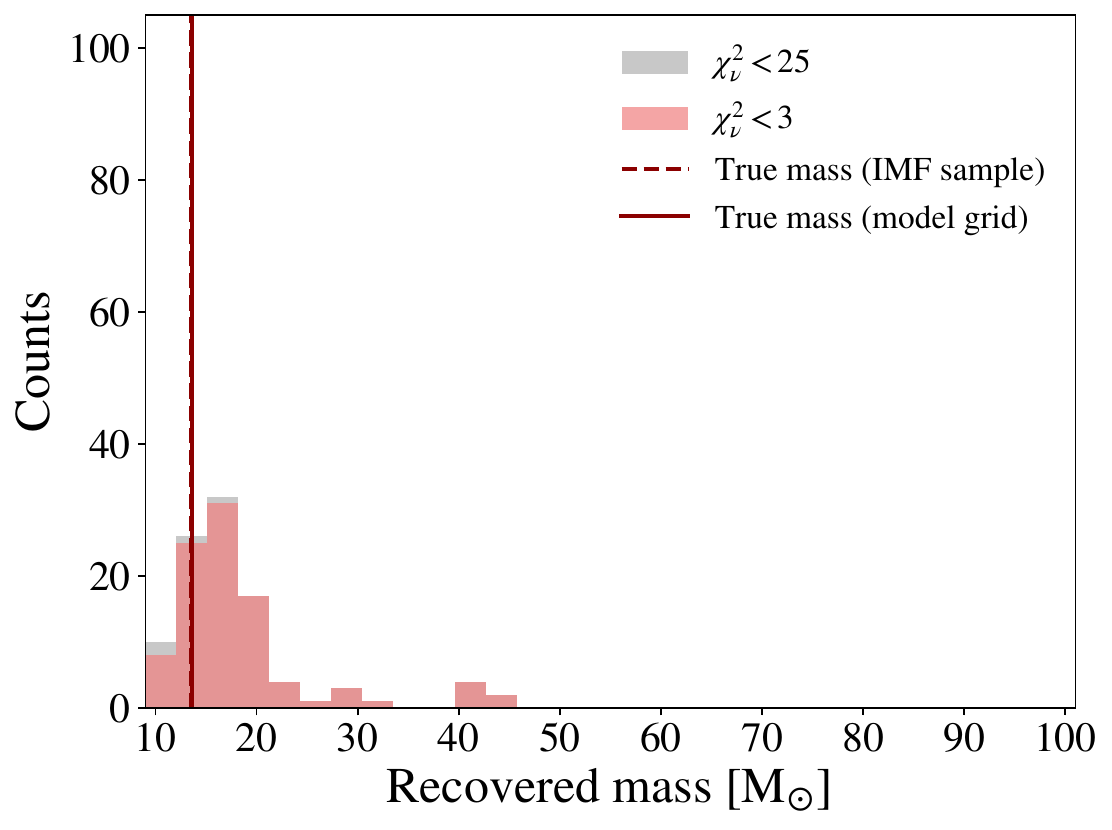}
\end{subfigure}%
\begin{subfigure}[b]{0.32\textwidth}
    \centering
    \includegraphics[width=\textwidth]{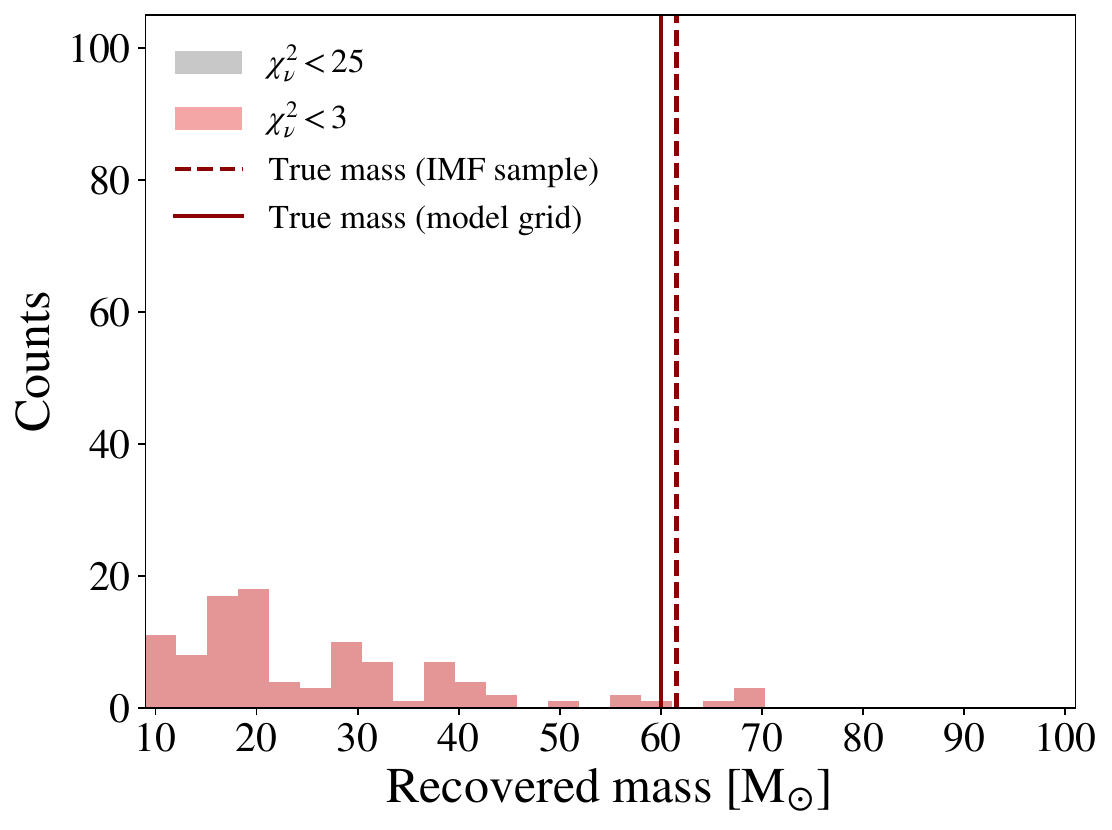}
\end{subfigure}%
\begin{subfigure}[b]{0.32\textwidth}
    \centering
    \includegraphics[width=\textwidth]{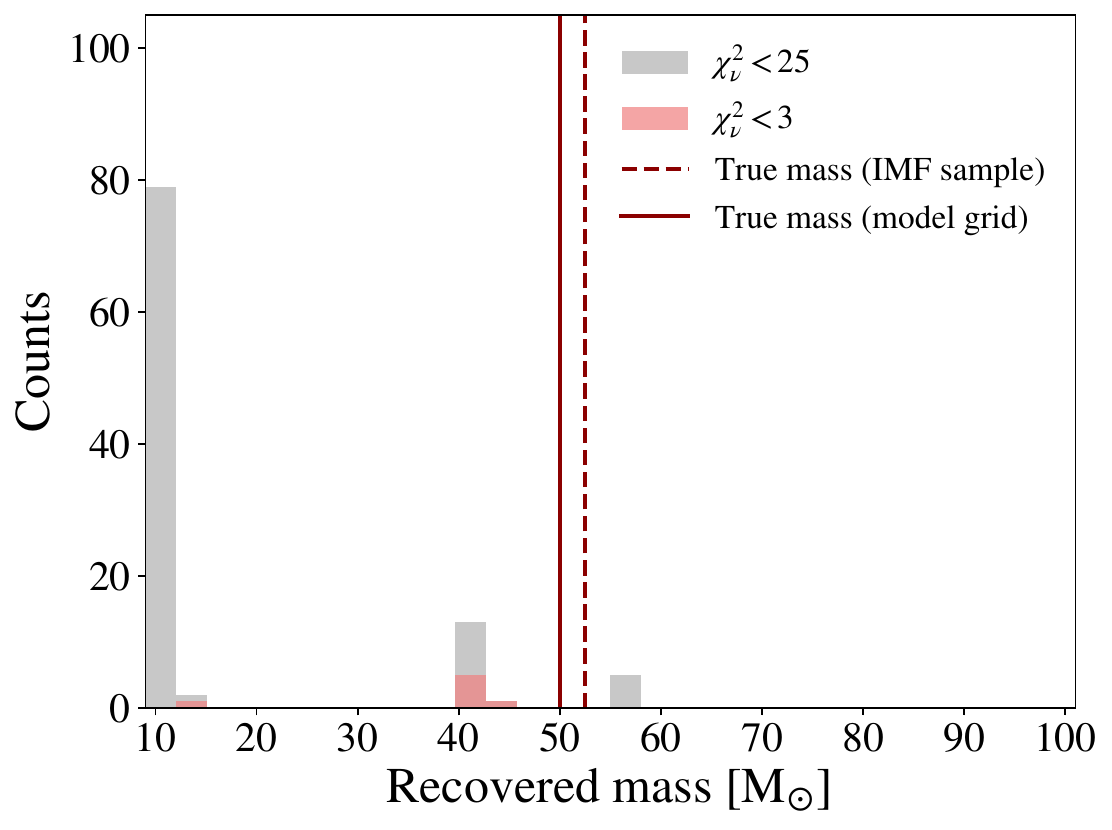}
\end{subfigure}\\
\begin{subfigure}[b]{0.32\textwidth}
    \centering
    \includegraphics[width=\textwidth]{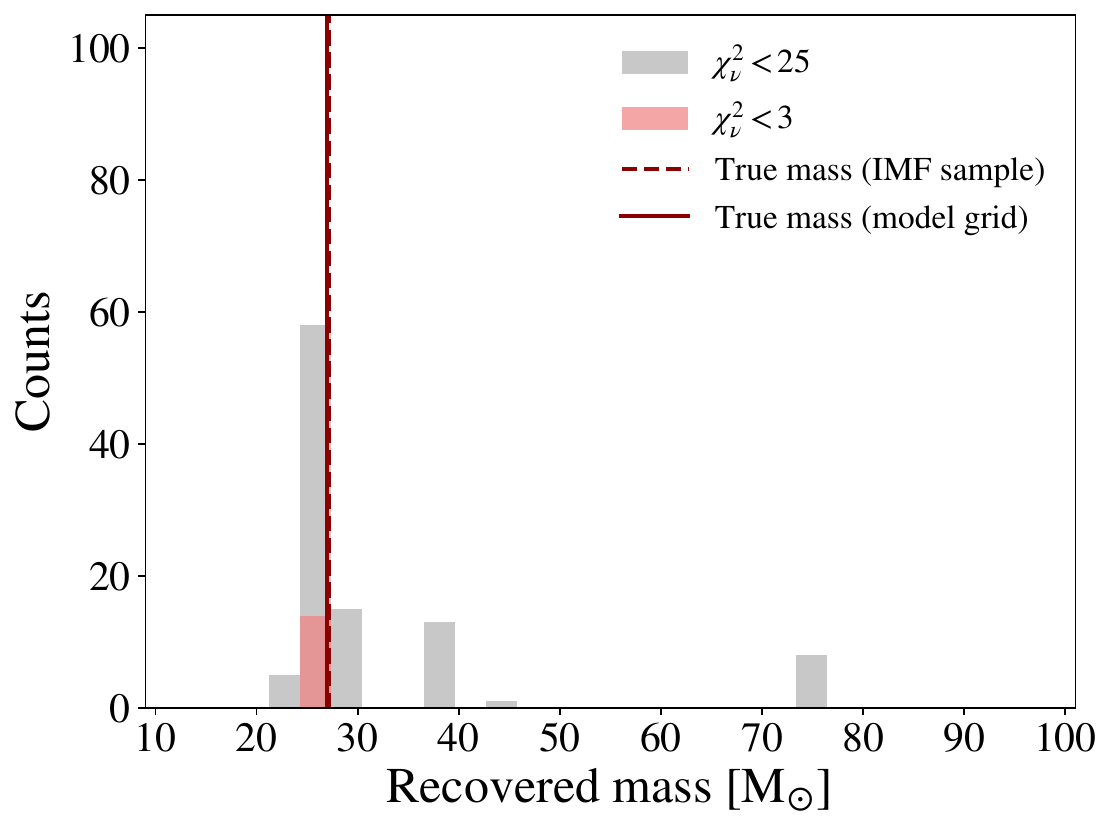}
\end{subfigure}%
\begin{subfigure}[b]{0.32\textwidth}
    \centering
    \includegraphics[width=\textwidth]{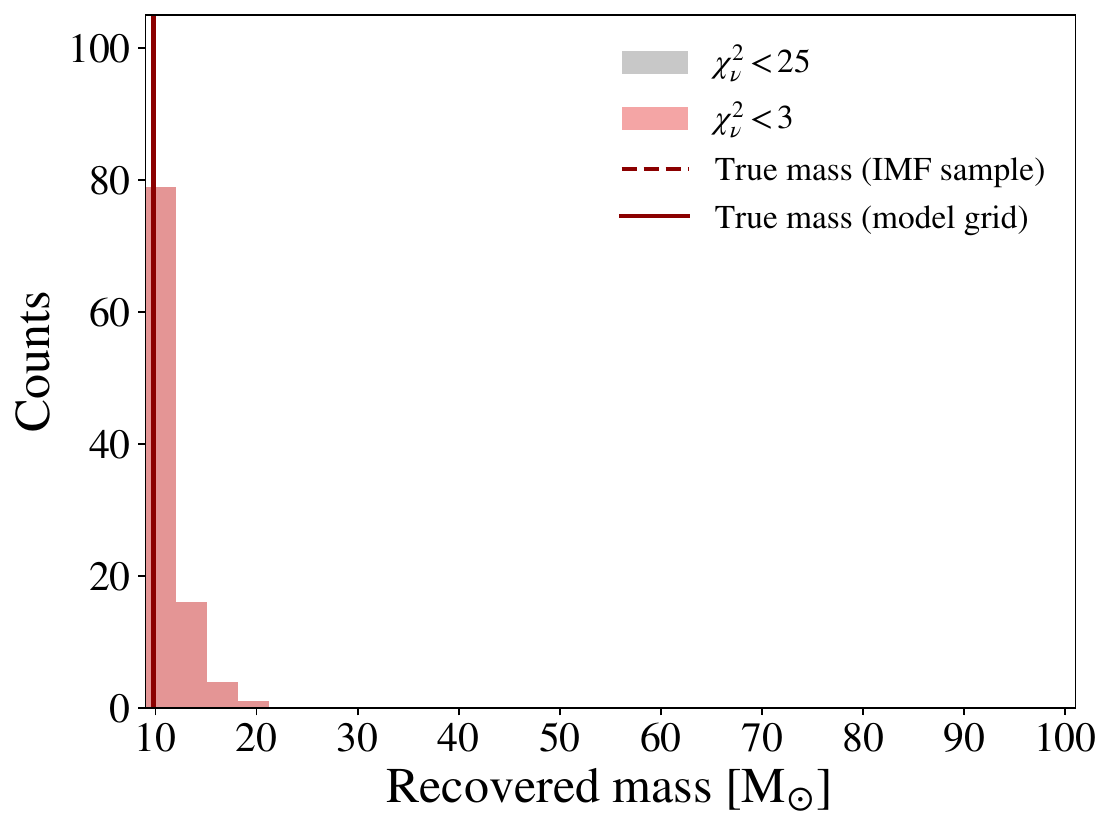}
\end{subfigure}%
\begin{subfigure}[b]{0.32\textwidth}
    \centering
    \includegraphics[width=\textwidth]{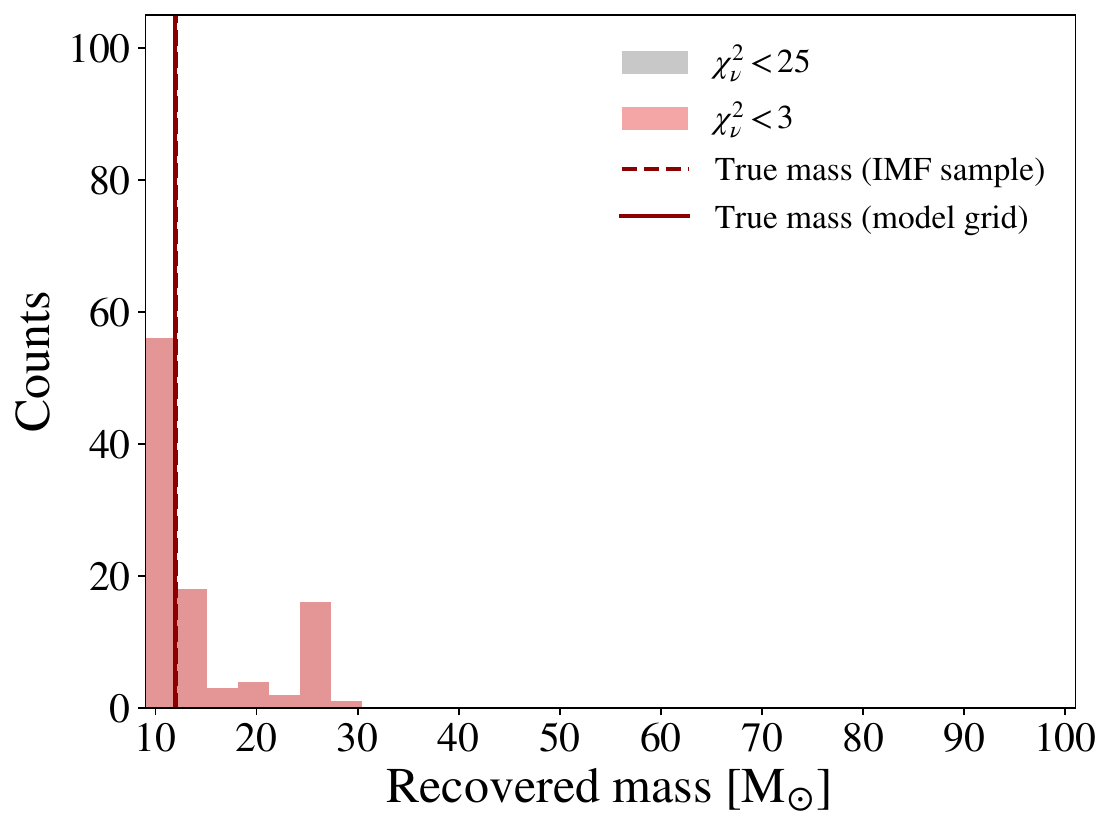}
\end{subfigure}\\
\begin{subfigure}[b]{0.32\textwidth}
    \centering
    \includegraphics[width=\textwidth]{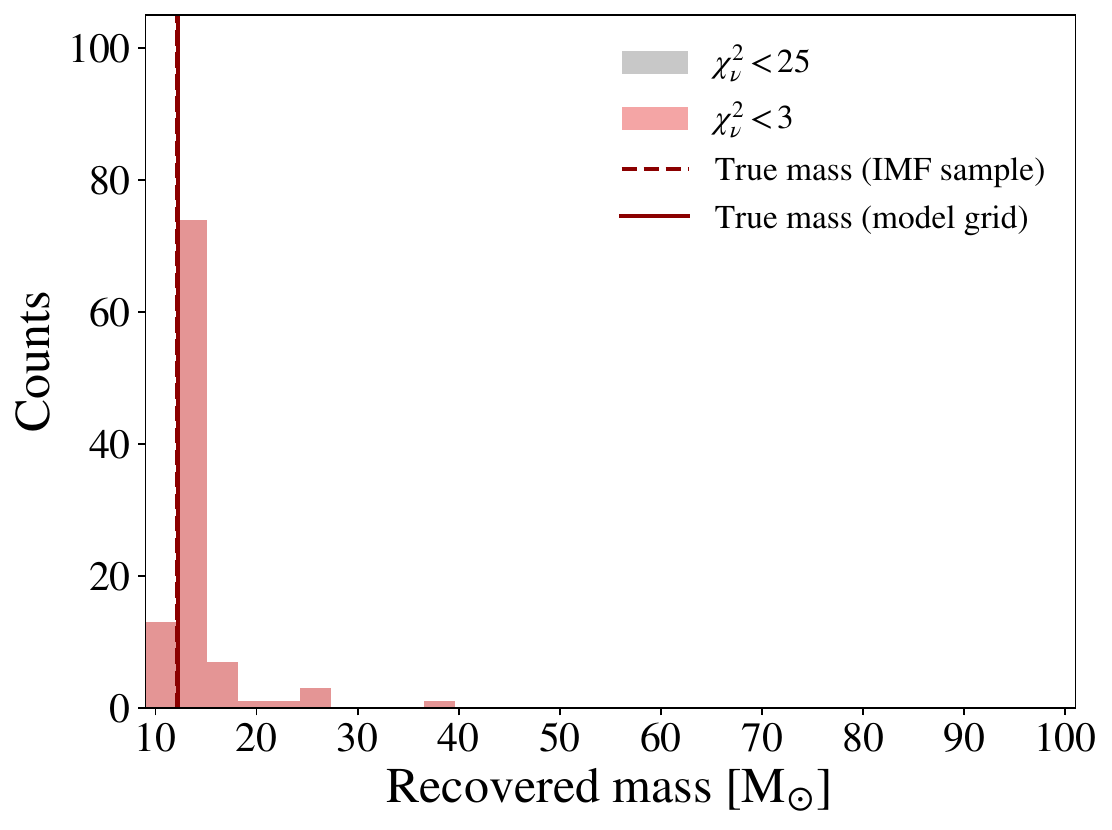}
\end{subfigure}%
\begin{subfigure}[b]{0.32\textwidth}
    \centering
    \includegraphics[width=\textwidth]{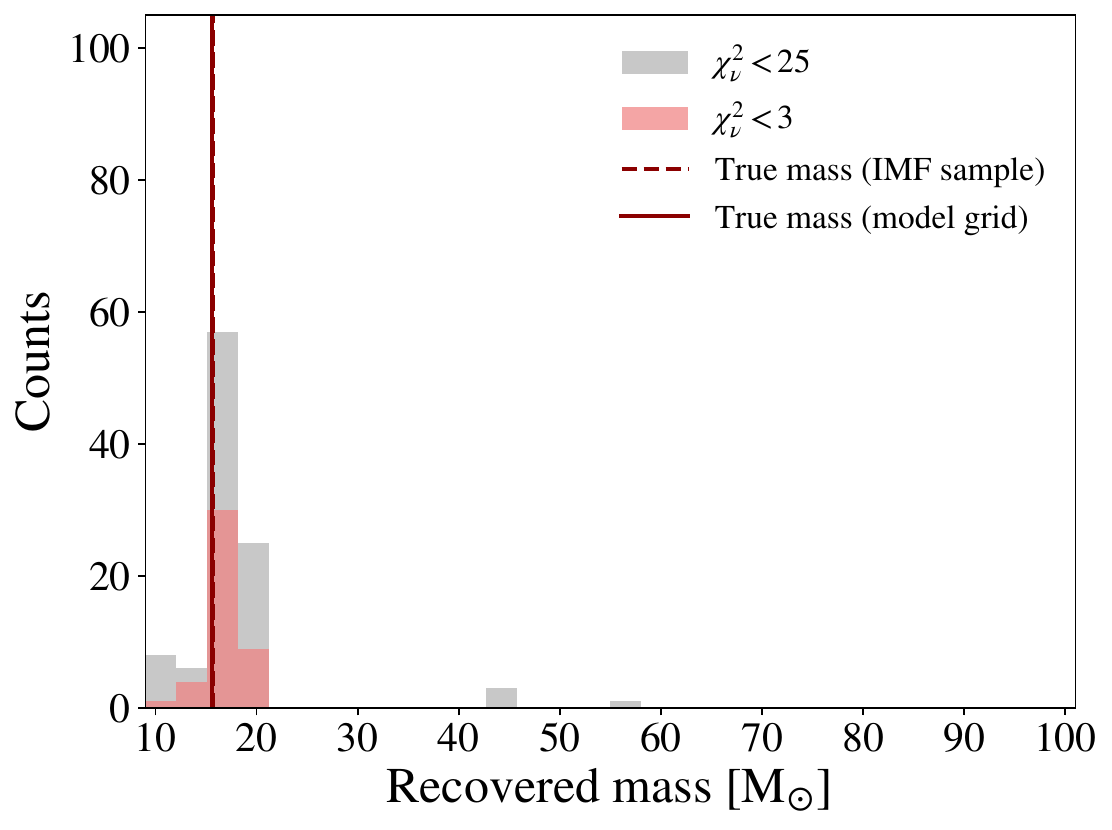}
\end{subfigure}%
\begin{subfigure}[b]{0.32\textwidth}
    \centering
    \includegraphics[width=\textwidth]{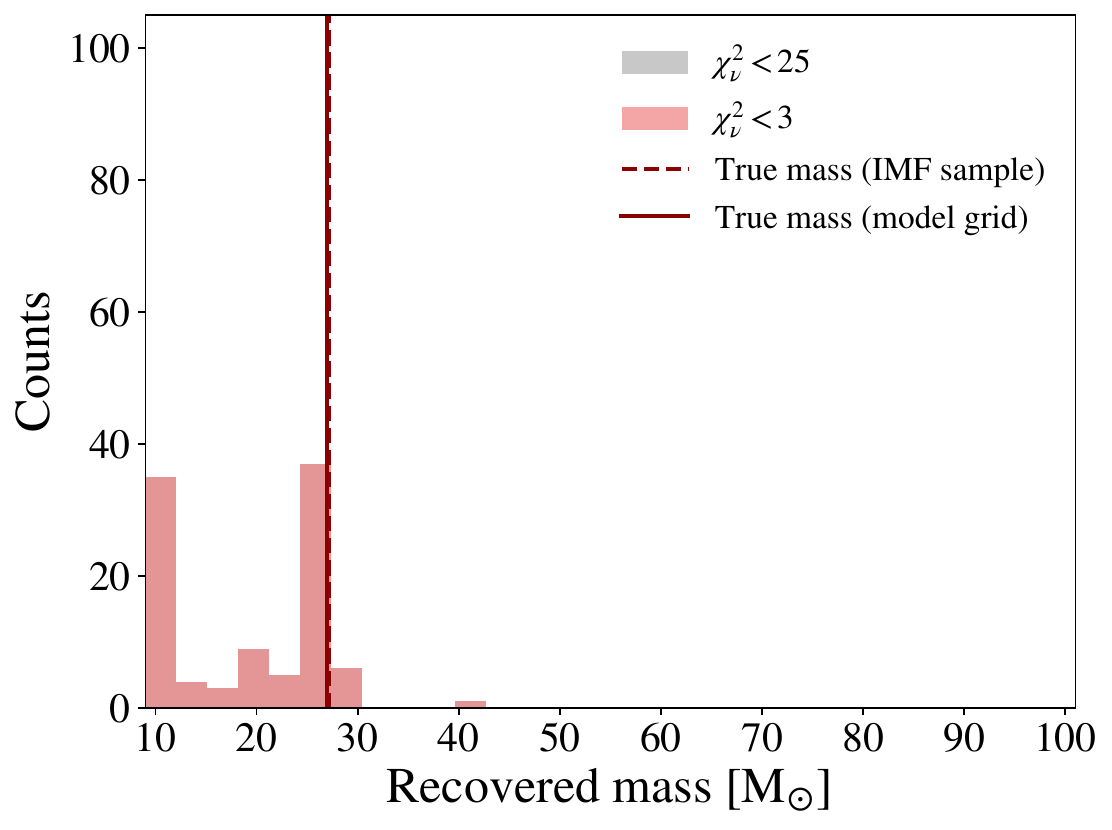}
\end{subfigure}
\caption{Distributions of best-fit $M_{\rm ZAMS}$ estimates from \texttt{STARFIT}, after 100 random perturbations of the abundances, for the no-dilution synthetic test with $\alpha_{\rm true}=2.35$. Each panel represents a different EMP star. We show solutions with both $\chi_{\nu}^2<3$ and $\chi_{\nu}^2<25$, in red and grey respectively. Vertical dashed and solid red lines show the true $M_{\rm ZAMS}$ masses and the nearest HW12 grid values.}
\label{fig:mass_histograms}
\end{figure}

Fig.~\ref{fig:mass_histograms} shows the distributions of best-fit ZAMS masses from \texttt{STARFIT} for our synthetic test with $\alpha_{\rm true}=2.35$, in the case without minimum-dilution and remnant-mass conditions. Each panel shows the $M_{\rm ZAMS}$ distributions for an individual mock EMP star, after 100 perturbations of its abundances (see Sect.~\ref{sec:methods_synthetic_test}). We show both solutions with $\chi_{\nu}^2<3$ (red histograms) and $\chi_{\nu}^2<25$ (grey histograms). Vertical red lines show the masses initially drawn from the ``true'' IMF (dashed), and the corresponding nearest values in the HW12 grid (solid).

These panels allow to get a clear view of the model degeneracy discussed in the main body of the paper, in the context of our forward-modeling framework. Namely, applying \texttt{STARFIT} on different abundance perturbations for the same EMP star, one does not get a well constrained best-fit progenitor mass, but rather a distribution of values that can cover a large portion of the model $M_{\rm ZAMS}$ range, even for $\chi_{\nu}^2<3$. In other words, models with different (or even antithetical) $M_{\rm ZAMS}$ can explain the same perturbed abundance pattern. In some cases, the peak of the distribution is compatible with the true model-grid $M_{\rm ZAMS}$, so that the main effect of model degeneracy is to spread the solutions to higher and/or lower values, thus enhancing the uncertainty in the $M_{\rm ZAMS}$ estimate. However, in other cases the distribution can peak quite far from the true $M_{\rm ZAMS}$, it can have multiple prominent peaks, or rather it can be flat and spread out over a large range of values. In such cases, the model degeneracy significantly biases the recovered $M_{\rm ZAMS}$ estimate, to lower or higher values with respect to the truth. This is even more true for solutions with $\chi_{\nu}^2<25$, due to the loss of constraining power, which is the reason why a more-stringent $\chi_{\nu}^2<3$ is preferred in our analysis. Lower $\chi_{\nu}^2$ cuts would instead excessively reduce the number of solutions that survive, drastically suppressing the EMP sample size actually used in the IMF fitting.

Fig.~\ref{fig:mass_histograms} is the counterpart of Fig.~\ref{fig:model_degeneracy} from Sect.~\ref{sec:results_meth_test}, showing the $M_{\rm ZAMS}$ estimates recovered with our procedure as a function of the true model-grid $M_{\rm ZAMS}$ values. Qualitatively, each median point and 16-th/84-th percentiles error bars describe and correspond to a distribution of best-fit $M_{\rm ZAMS}$ solutions in a single panel of Fig.~\ref{fig:mass_histograms}. The two figures are thus complementary in providing a view of the model degeneracy affecting the Pop III IMF estimation.

\section{Pop III IMF with remnant-mass condition}\label{sec:appendix_explodability}

In this section, we describe in more detail how we implemented the remnant-mass condition from \cite{Zhang_2008,Jiang_2024,Jiang_2025} into our Pop III IMF fitting procedure. The observable Pop III IMF was modified from a simple power law to the following form \citep{Jiang_2025}:
\begin{equation}
p(M)\propto\zeta(M)\cdot M^{-\alpha},
\end{equation}
where $\zeta(M)=1$ if a star with mass $M$ satisfies the criterion, and $\zeta(M)=0$ otherwise. While \cite{Jiang_2025} assumed a fixed $\zeta(M)$, featuring two explodability windows, we empirically built this function based on our own mass-energy-mixing grid (Sect.~\ref{sec:methods_grid}), for consistency. Specifically, we assigned $\zeta(M)=1$ only if $M$ had at least one energy-mixing combination satisfying the remnant-mass condition, i.e., with the remnant mass not exceeding $M_{\rm bary}$ (Sect.~\ref{sec:discussion_explodability}). We refer to the set of masses with $\zeta=1$ as $\{M_{\rm i}\}$.

Moreover, instead of extracting the true masses for our synthetic test from a continuous power-law IMF (\ref{sec:methods_synthetic_test}), we directly sampled them from $\{M_i\}$, with weights $w_{\rm i}\propto M_i^{-\alpha}\cdot \Delta M_i$. $\Delta M_i$ is the local bin width, and allowed to correct for the varying grid resolution across different mass ranges.

Finally, we substituted the continuous likelihood from Eq.~\ref{eq:likelihood} with a discrete likelihood normalized within ${M_i}$:

\begin{equation}
\begin{aligned}
p(M_k|\alpha)&=M_k^{-\alpha}\cdot\Delta M_k/\sum_iM_i^{-\alpha}\cdot\Delta M_i,\\\\
\ln \mathcal{L}(\alpha)&=\sum_k\ln p(M_k|\alpha),
\end{aligned}
\end{equation}
where $k$ runs over the recovered masses.

\section{Comparison with Jiang. et al. 2025}\label{sec:appendix_comparison}

The analysis of \cite{Jiang_2025} differs from ours in several respects. They selected a sample of EMP stars with a metallicity cut of $\rm [Fe/H]<-3$, only considered the 11 most-common elements, and corrected the abundances of Na, Mg and Al for non-LTE effects. Following a Bayesian approach, they adopted a $\chi^2$-defined likelihood, $\pi(\rm y|\theta)=exp(-\chi_{\nu}^2/2)$, where $\rm y$ are the observed abundances and $\theta$ the stellar properties, and computed posterior distributions as $p(\theta|\rm y)\propto\pi(\rm y|\theta)p(\theta)$, where $p(\theta)$ is a uniform prior also accounting for the model-grid resolution. They fitted CDFs of the inferred masses jointly with the explosion energy distribution, imposing a relation between the mass and energy slopes, and smoothing the distributions with Gaussian kernels. Moreover, they imposed a condition on their IMF model that assumed explodability windows in the $[10,15]\, \msun$ and $[30,40]\, \msun$ ZAMS mass ranges.

\begin{figure}
\centering
\includegraphics[width=\textwidth]{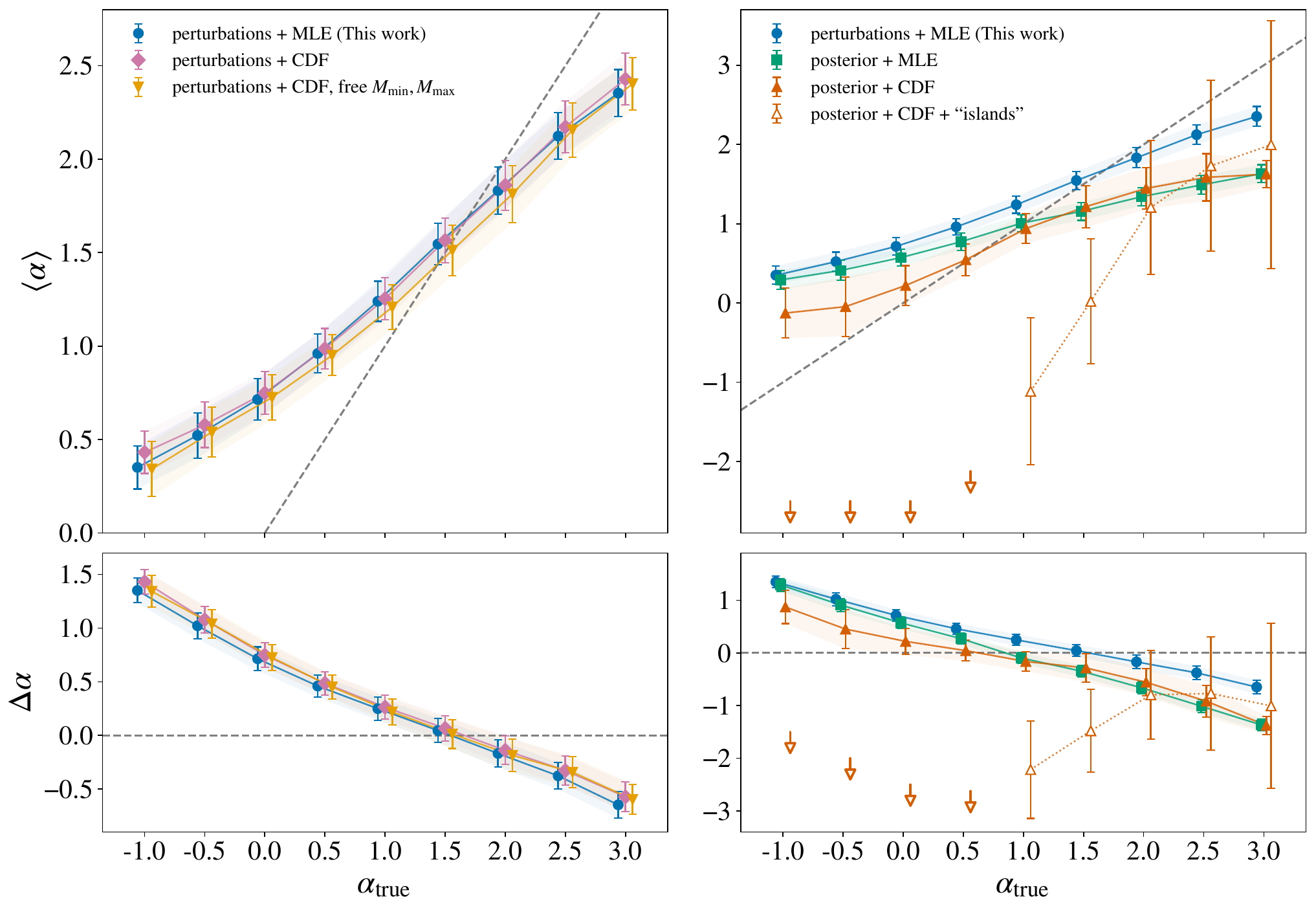}
\caption{Pop III IMF slope estimate as a function of $\alpha_{\rm true}$ from our no-dilution synthetic test on 100 mock EMP abundances, as in Fig.~\ref{fig:bias_vs_alpha}, for alternative mass-distribution and IMF inference methods. \textit{Left panel}: Monte-Carlo mass distributions from EMP abundance perturbations, with unbinned MLE versus CDF fitting, and fixed vs free $M_{\rm min}$, $M_{\rm max}$. \textit{Right panel:} Monte-Carlo perturbations vs Bayesian mass posteriors, with unbinned MLE vs CDF fitting. In the last legend entry, ``islands'' indicates the explodability windows from \citet{Jiang_2025}, that we tried to impose onto our framework.}
\label{fig:meth_comparison}
\end{figure}

In Fig.~\ref{fig:meth_comparison}, we compare the outcome of the synthetic test on a mock sample of 100 EMP stars, for combinations of our Monte-Carlo posteriors and unbinned-MLE fitting methodology, Bayesian posteriors, mass CDFs, and explodability windows. We found that adopting Bayesian posteriors with unbinned MLE more than doubles the modeling bias at $\alpha_{\rm true}\gtrsim 1-1.5$ with respect to Monte-Carlo perturbations, while it slightly reduces the bias at $\alpha_{\rm true}<1$. If we instead combine Bayesian posteriors with mass CDFs, the bias is roughly halved at $\alpha_{\rm true}\lesssim 0.5$, but the uncertainties are enhanced by up-to a factor of 3 over the whole $\alpha_{\rm true}$ range. Moreover, $\langle\alpha\rangle$ saturates around 0 at low $\alpha_{\rm true}$ values, and around 1.5 for high $\alpha_{\rm true}$ values. This introduces a significant $\langle\alpha\rangle-\alpha_{\rm true}$ degeneracy, thus limiting the ability to correct for the bias and recover the ``true'' slope. We also explored the effect of forcing the \cite{Jiang_2025} explodability windows on top of the Bayesian-posteriors and mass-CDFs framework. For $\alpha_{\rm true}\leq 0.5$, the $\langle\alpha\rangle$ estimates fall outside the lower bound of -2.5 in the fit, so that only an upper limit can be inferred (as indicated by arrows in Fig.~\ref{fig:meth_comparison}). For higher $\alpha_{\rm true}$ values, both bias and uncertainties severely increase with respect to the other cases. Indeed, the assumption on the explodability windows drastically limits the range of allowed Pop III masses, thus hampering the predictive power of the framework. Outcomes thus depend strongly on the specific choice for the explodability windows, and will remain a significant uncertainty until these are provided on a robust theoretical basis.

\begin{figure}
\centering
\includegraphics[width=0.9\textwidth]{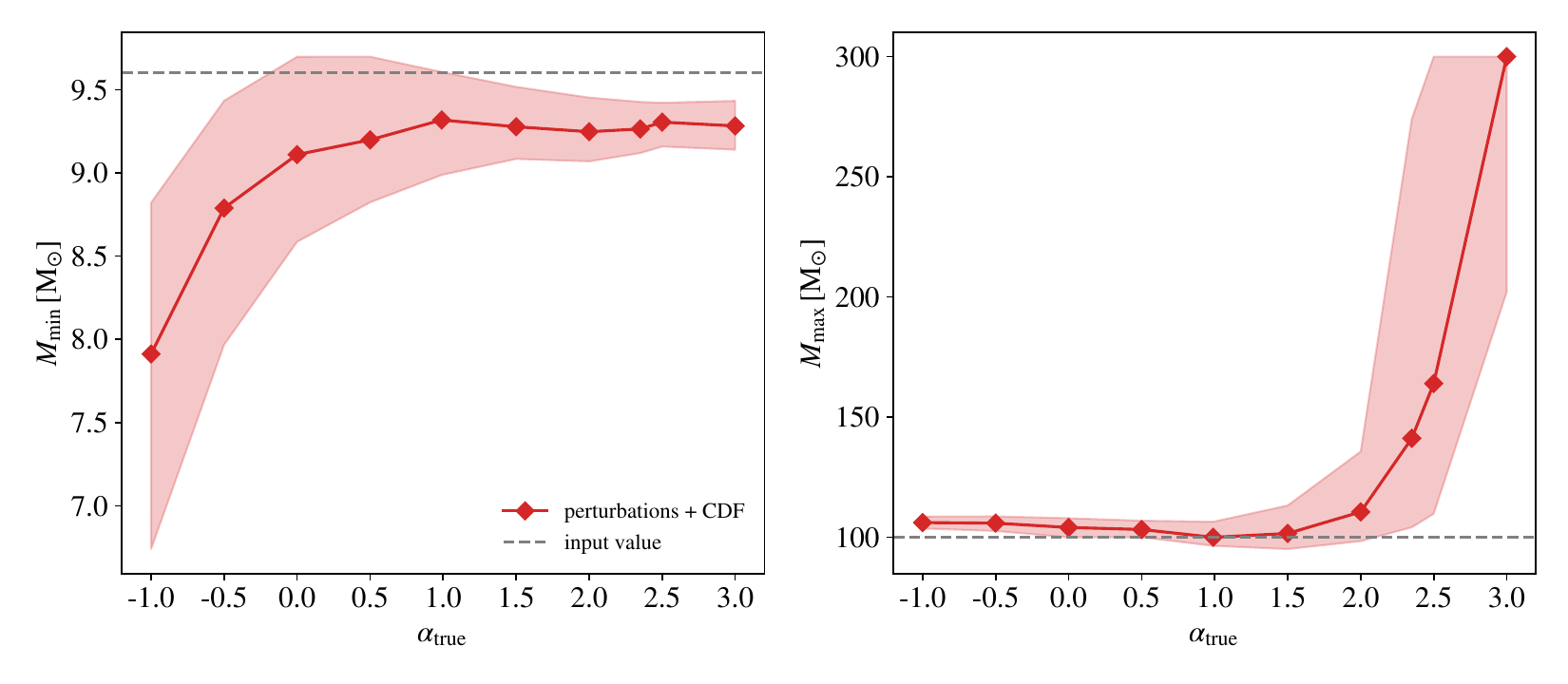}
\caption{\textit{Left panel:} $M_{\rm min}$ estimate as a function of $\alpha_{\rm true}$ from our no-dilution synthetic test on 100 mock EMP abundances, when adopting Monte-Carlo EMP-abundance perturbations and mass-CDF fitting as in \citet{Fraser_2017}. We report median values and 16-th/84-th percentiles in red, while dashed gray lines indicate the values injected in the test. \textit{Right panel:} Same for $M_{\rm max}$.}
\label{fig:meth_comparison_mmin_mmax}
\end{figure}


\bsp	
\label{lastpage}
\end{document}